\documentclass[12pt]{article}
\usepackage{amsmath,amssymb,amsthm,graphicx,lscape}
\usepackage[onehalfspacing]{setspace} \usepackage[margin=1in]{geometry}
\usepackage[longnamesfirst]{natbib}
\newtheorem{assumption}{Assumption}
\newtheorem{lemma}{Lemma}
\newtheorem{theorem}{Theorem}
\newtheorem{corollary}{Corollary}
\newcommand{\indep}{\mathrel{\perp\!\!\!\perp}}
\usepackage[colorlinks=true,linkcolor=black,urlcolor=blue,citecolor=black,pdfpagelabels=true]{hyperref}

\begin{document}
\title{Generalized Regression Discontinuity Extrapolation\thanks{An early version of this project was presented as ``Robust Regression Discontinuity Extrapolation'' at the University of Melbourne, Monash University, Macquarie University, and the University of Sydney in March 2025. We would like to thank seminar participants for helpful comments. Yu-Chin Hsu gratefully acknowledges the research support from the National Science and Technology Council of Taiwan (NSTC114-2410-H-001-080-MY3). The usual disclaimer applies.\\
{\bf Correspondence:} Yu-Chin Hsu,  Institute of Economics, Academia Sinica, Taipei, 115 Taiwan, \href{ychsu@econ.sinica.edu.tw}{ychsu@econ.sinica.edu.tw}.
Ying-Ying Lee, Department of Economics, University of California Irvine, Irvine, CA 92697, U.S.A.,  \href{mailto:yingying.lee@uci.edu}{yingying.lee@uci.edu}.  Shu Shen, 
Department of Economics,
University of California Davis, 
Davis, CA 95616, U.S.A.,
\href{shushen@ucdavis.edu}{shushen@ucdavis.edu}.
Takuya Ura, 
Department of Economics,
University of California Davis, 
Davis, CA 95616, U.S.A.,
\href{takura@ucdavis.edu}{takura@ucdavis.edu}.
}
}
\author{\begin{tabular}[t]{c@{\extracolsep{3em}}c} Yu-Chin Hsu & Ying-Ying Lee \\ Academia Sinica & University of California, Irvine \\ \ \\  Shu Shen & Takuya Ura \\ University of California, Davis & University of California, Davis
\end{tabular}}
\maketitle

\begin{abstract}
This paper studies the identification and estimation of regression discontinuity (RD) extrapolation processes that measure policy effects away from the running variable cutoff. Our proposed semi-parametric identification strategy uses weaker assumptions than those previously adopted in the literature and, at the same time, enjoys a new robustness property of reducing to classic nonparametric RD identification when the magnitude of extrapolation goes to zero. We apply our proposed method to extend the empirical analysis in \citet{lindoetal:2010} on college academic probation to students who are not exactly at the probation GPA cutoff.  We find that probation increases the probability of leaving university after the first year. This discouragement effect, which \citet{lindoetal:2010} documented at the cutoff, becomes larger as students' first-year GPA falls further below the probation cutoff. In contrast, the improvement in the second-year GPA of students who stay in college after being placed on probation is statistically significant only for students within about 0.2 to 0.25 grade points of the cutoff.
\end{abstract}

\newpage 
\section{Introduction}
Regression discontinuity (RD) has been a popular model setup studied in econometrics and adopted in empirical social science studies. Its idea can be traced back to \citet{Thistlethwaite1960} and was later formalized and developed in seminal work by \citet{Hahn2001}, \citet{Porter2003},  \cite{Imbens2008}, \citet{Lee2008}, \citet{Calonico2014}, and \citet{Calonico2019}, among many others. Models based on the RD design allow researchers to nonparametrically identify policy impacts with minimal assumptions. At the same time, identification is restricted to the policy effects for marginal individuals at the policy eligibility cutoff, which is a major limitation of the design \citep{Battistin2008,WingCook2013,Imai2016}. 

This paper addresses this limitation. We extrapolate the treatment effect away from the cutoff by considering a generalized framework that incorporates two existing routes of extrapolation strategies in the literature. The first route is to use covariates.  \citet{Angrist/Rokkanen:2015} propose an extrapolation strategy based on the conditional mean independence assumption (CIA). Under CIA, the untreated mean conditional on covariates and the running variable does not depend on the value of the running variable, which enables us to identify the missing untreated mean at any value of the running variable from the information of untreated observations. The extrapolation strategy of~\citet{Angrist/Rokkanen:2015} has been implemented in practice: \citet{Hainmuelleretal2015} study the incumbency advantage in U.S.\ elections for statewide offices beyond those 50-50 districts, and \citet{Albaneseetal2022} examine the relationship between fiscal redistribution and populism using a spatial RD in the Italian context and extrapolating away from the geographical border that determines treatment eligibility. \citet{palomba2024getting} implements the method of \citet{Angrist/Rokkanen:2015} in Stata and provides a data-driven method to choose covariates for which the CIA tests do not reject. 

The second route is to use a polynomial expansion, exploiting smoothness restrictions and derivatives at the cutoff.
In the absence of covariates, \citet{DiNardoLee2011} argue for approximating the untreated mean beyond the cutoff by a Taylor expansion of the untreated mean function at the cutoff. 
The working paper of \citet{AAP2011} implements a
first-order version to study exam-school offer effects above
admissions cutoffs.
\citet{DongLewbel} identify the derivative of the treatment effect with respect to the running variable at the cutoff in sharp and fuzzy RD designs and show that, under a local policy invariance assumption, it equals the marginal effect of moving the cutoff. 
\citet{Dowd2020} uses higher-order derivative bounds on  the untreated mean function to bound the treatment effects away from the cutoff. 
\citet{Okamoto2026} constructs uniform confidence bands for extrapolated effects under local linearity of the treatment effect function.

In this paper, we develop a generalized RD extrapolation framework that combines the two routes discussed above: conditioning on covariates and Taylor expansion at the cutoff. Our identifying assumption requires the missing untreated mean to follow a polynomial continuation conditional on covariates. 
We recover the untreated mean at each target value of the
running variable by integrating this continuation over the covariate
distribution at that target, and substract it from the observed treated
mean to identify the treatment effect.
The observed untreated regression can have a different shape, since it enters the continuation only through its level and derivatives at the cutoff. To the best of our knowledge, this paper provides the first point-identification result that uses covariates in the Taylor expansion at the cutoff to extrapolate treatment effects away from the cutoff. In the absence of covariates, the construction reduces to that of \cite{DiNardoLee2011}. When the polynomial order is zero, our assumption is a one-sided boundary version of the CIA of~\citet{Angrist/Rokkanen:2015}, and the two extrapolations coincide when the CIA is true. \citet{DongLewbel} and \citet{Imai2016} also extrapolate linearly beyond the cutoff, but covariates enter their regressions only as additive controls, so the slope does not vary with covariates. In a partial identification framework, \citet{Sun2023} imposes smoothness restrictions conditional on covariates to bound, rather than point identify, treatment effects away from the cutoff.\footnote{In a treatment effect model, \cite{HLL2022} also consider extrapolation and refer to the resulting estimands as counterfactual average treatment effects. Identification relies on the assumption that the conditional average treatment effects given the covariates are identical across the status quo and counterfactual environments. The counterfactual average treatment effects can then be obtained by integrating the conditional average treatment effects in the status quo environment with respect to the covariate distribution of the counterfactual population.}

There are two advantages of our approach over~\citet{Angrist/Rokkanen:2015}. First, we relax their CIA condition, which can be too strong in many empirical applications.\footnote{\citet{Battistin2008} test, at the policy eligibility cutoff, the selection-on-observables assumption that justifies extrapolating treatment effects away from it. \citet{Mealli2012} reject this assumption in a study of the effect of Italian university grants on student dropout and extrapolate under difference-in-differences type assumptions that compare applicants and non-applicants.} For example, in the Boston exam school application,~\citet{Angrist/Rokkanen:2015} find that the CIA condition fails to hold for 7th-grade applicants, as the relationship between the running variable and potential outcomes seems to persist after conditioning on covariates. 
\citet{Hainmuelleretal2015} find that CIA tests do not reject
for statewide elections within five percentage points of the
50\% vote-share threshold on either side, but provide only
partial support in a wider window and less
favorable evidence for U.S.\ House elections. \citet{Imai2016} confirm this strong conditional association between the running variable and potential outcomes near the threshold in House elections and a weaker one for statewide offices, but caution that insignificant slopes may reflect low power and argue for extrapolating with nonzero slopes.  

Second, we point out that the identification strategy discussed in~\citet{Angrist/Rokkanen:2015} is not robust to classic threshold RD when the magnitude of the extrapolation goes to zero. At the cutoff, the estimand of~\citet{Angrist/Rokkanen:2015} generally differs from the RD estimand when the CIA fails. Our extrapolation, instead, is anchored at the RD estimand. At the cutoff, our extrapolation function reduces to the standard RD estimand whenever the covariate-averaged one-sided limit of the untreated conditional mean equals the untreated mean at the cutoff, even when the polynomial continuation assumption used for extrapolation does not hold. 
Intuitively, this is because violations of the polynomial continuation assumption bias the extrapolation estimand only through the remainder of the polynomial approximation, and the remainder shrinks toward the cutoff.

We discuss extrapolation away from the running variable cutoff in both sharp and fuzzy RD settings and propose a semi-parametric two-step estimation procedure. In the first step, we estimate the level and derivatives of the untreated mean at the cutoff by a varying-coefficient local polynomial regression that is nonparametric along the dimension of the running variable, and we use these estimates to generate counterfactual outcome means. In the second step, we carry out a local polynomial regression using the difference between the observed outcome and the extrapolated counterfactual outcome. We show that the proposed two-step estimator is asymptotically normal and derive its asymptotic variance from the proper influence function that accounts for the estimation error in both steps. In fuzzy designs, we extrapolate the reduced form and the first stage separately and identify the local average treatment effect for compliers at extrapolation targets by their ratio. When both polynomial orders are zero, our fuzzy estimand coincides with that of~\citet{Angrist/Rokkanen:2015} under their generalized CIA.

For empirical illustration, we revisit \cite{lindoetal:2010} who study the effect of college academic probation. \cite{lindoetal:2010} find that placing students on academic probation after the first year can discourage them from returning to school, although those who stay see improved academic performance. Because \cite{lindoetal:2010} use a classic threshold RD analysis, their findings are limited to marginally treated students at the probation GPA cutoff. We extend the analysis to students placed on academic probation in general. Specifically, we find that the discouragement effect grows as a student's first-year GPA falls further below the cutoff, while the positive impact of academic probation on the second-year GPA shrinks and is statistically significant only for students whose first-year GPA is no more than about 0.2-0.25 points below the probation cutoff. Our analysis illustrates how the proposed extrapolation strategy can complement classic RD identification in empirical studies.       

Other approaches use additional comparison information or impose different restrictions on potential outcomes. For example,
\citet{WingCook2013} propose using data from a pre-intervention period to estimate the functional relationship between the running variable and the outcome to carry out the extrapolation exercise.  
\citet{BertanhaImbens2020} focus on the fuzzy design and use the independence of potential outcomes from the compliance type conditional on the running variable, which allows them to identify treatment effects for always-takers and never-takers and away from the cutoff. 
\citet{Cattaneo2021} use multiple cutoffs to study the extrapolation of RD. 
\citet{deaner2025extrapolation} use the comonotonicity of the treated
and untreated conditional means to match the target covariate
profiles to the points on the treatment frontier with the same
observed conditional mean, where such matches exist.

The paper is organized as follows. Section~\ref{sec: model} presents the model and identification results with the sharp RD design. We propose a new extrapolation strategy and show that the proposed identification strategy is robust to classic threshold RD in the sense that the required extrapolation condition is not needed when the magnitude of extrapolation goes to zero. Section~\ref{sec: est_inf} proposes semi-parametric estimation and inference methods. Section~\ref{sec: fuzzy RD} extends the proposed method to the fuzzy RD setting. Section~\ref{sec: mc} performs Monte Carlo simulations.  Section~\ref{sec: app} applies the proposed method to the college academic probation dataset from \citet{lindoetal:2010}. The appendix collects mathematical proofs.

\section{Model and Identification} \label{sec: model}
\subsection{Model Set-up Under Sharp RD} \label{subsec: SRDsetup}
Consider the sharp regression discontinuity (RD) design where the treatment status is fully decided by whether the running variable $R$ passes the RD cutoff or not. Specifically, we have
\begin{align*}
Y&=Y(1)D+Y(0)(1-D) \nonumber \\
D&=1\{R\geq 0\},
\end{align*}
where random variables $Y(1)$ and $Y(0)$ are potential outcomes with and without the treatment; $\mathbb E|Y(d)|<\infty$ for both $d=0,1$. The running variable cutoff for treatment status is normalized to zero. The treatment decision could be viewed as ``as-if random'' in a small neighborhood around the cutoff. This local randomness feature facilitates nonparametric identification of the average treatment effect (ATE) for marginal individuals at the running variable cutoff, with
$$
ATE(0)\equiv \mathbb E[Y(1)-Y(0)\mid R=0]=\mathbb E[Y\mid R=0]-\lim_{r\nearrow 0} \mathbb E[Y\mid R=r]
$$
under mild smoothness conditions imposed on the conditional means of potential outcomes. 

In practice, researchers may be interested in identifying  average treatment effects beyond the running variable cutoff. For example, researchers may be interested in identifying $ATE(r) \equiv \mathbb E[Y(1)-Y(0)\mid R=r]$ for some $r>0$ or $ATE([a,b]) \equiv \mathbb E[Y(1)-Y(0)\mid R\in [a,b]]$ for some $b>a>0$.\footnote{Although we focus on identifying $ATE(r)$ for $r>0$ in this section, all results on identification, estimation, and inference discussed in this paper extend straightforwardly to $ATE(r)$ for $r< 0$.} Under the sharp RD set-up, both estimands are average treatment effects on the treated. In this paper, we focus on the function:
\begin{align*}
r\mapsto   ATE(r) \equiv \mathbb E[Y(1)-Y(0)\mid R=r], \text{ for all } r\geq 0,
\end{align*}
which describes how treatment effects vary with the running variable under the existing cutoff rule.\footnote{The estimand does not, in general, identify the effect of changing the cutoff: when individuals adjust their behavior in response to a new threshold, both the distribution of the running variable and the composition of individuals at a given value may change. The local policy invariance assumption of \citet{DongLewbel} requires the treatment effect at a given value not to change, to first order, with the cutoff.} The identification strategy to be proposed could be extended to $ATE(\mathcal{A})\equiv \mathbb E[Y(1)-Y(0)\mid R \in \mathcal{A}]$ easily, for any pre-determined $\mathcal{A}\subset \mathbb R_+$.

\citet{Angrist/Rokkanen:2015} propose to identify $ATE(\cdot )$ using a conditional mean independence assumption (CIA) that imposes the independence between the running variable and the average potential outcome after conditioning on a vector of covariates $X$. Specifically,~\citet{Angrist/Rokkanen:2015} assume that
\begin{equation}\label{eq: CIAassumption}
\mathbb E[Y(d)\mid R,X]=\mathbb E[Y(d)\mid X], \ \ \text{for $d=0,1$.}
\end{equation}

The above assumption identifies $ATE(\cdot )$ because it identifies, for example, the mean counterfactual outcome $\mathbb E[Y(0)\mid R=r]$ for all $r\geq 0$:
\begin{align*}
\mathbb E[Y(0)\mid R=r]&=\mathbb E\left[
\mathbb E[Y(0)\mid R=r,X]\mid R=r\right]=\mathbb E\left[\mathbb E[Y(0)\mid R < 0,X]\mid R=r\right]
\\
&=\mathbb E\left[\mathbb E[Y\mid R < 0,X]\mid R=r\right].
\end{align*}

The following lemma summarizes the identification strategy of \citet{Angrist/Rokkanen:2015}. Under sharp RD, the identifying assumption has testable implications that are straightforward to implement, as discussed in~\citet{Angrist/Rokkanen:2015}.

\begin{lemma}[Angrist and Rokkanen, 2015] \label{lemma: AK}
Let $\lambda(X)=\mathbb P(D=1\mid X)=\mathbb P(R\geq 0\mid X)$ be the propensity score function for receiving the treatment. The CIA condition in equation~\eqref{eq: CIAassumption} and the overlap condition $0< \lambda(X)<1$ imply that, for all $r\geq 0$, 
\begin{align*}
 ATE(r)& =\mathbb E[Y-\mathbb E[Y\mid R < 0,X] |R=r] = \mathbb E\left[\frac{Y\left(D-\lambda(X)\right)}{\lambda(X)\left(1-\lambda(X)\right)}\frac{f_{R|X}(r|X)}{f_R(r)} \right],
\end{align*}
where $f_{R|X}(\cdot |x)$ is the conditional density of $R$ given $X=x$ and $f_R(\cdot )$ is the marginal density of $R$. 
\end{lemma}

The role of covariates in the extrapolation approach of \citet{Angrist/Rokkanen:2015} differs from their role in traditional threshold RD designs, where they are used to improve efficiency (\citealp{Imbens2008,Calonico2019}) or to analyze treatment effect heterogeneity (\citealp{Hsu_Shen:2020,Calonico2025}). \citet{Angrist/Rokkanen:2015} propose to estimate parametrically the first-stage propensity score function $\lambda(\cdot )$ and test the CIA condition.\footnote{For testing,~\citet{Angrist/Rokkanen:2015} suggest subsample regressions of $Y$ on $R$ and $X$ using observations above or below the threshold. Statistical significance of the running-variable slope indicates failure of the CIA condition.}

\subsection{Identification Under Weaker Conditions} \label{subsec: benchmarkidentification}
In this paper, we propose to identify $r \mapsto ATE(r)$ under the following assumption, which is strictly weaker than~\citet{Angrist/Rokkanen:2015}'s CIA condition. 

\begin{assumption}\label{ass: cfa}
Let $\mathbf{g}_L(r)=(1/0!,r/1!,\cdots,r^L/L!)'$, where $L$ is a pre-determined non-negative integer. Let $\gamma_0^*(R,X)=\mathbb E[Y(0)\mid R,X]$. 
Let $L^2(R,X)$ be the parameter space for $\gamma_0^*$  and $\gamma$ be a generic parameter value. Define 
$$
\delta_L(\gamma(r,x))=\left(\gamma(r,x),\frac{\partial}{\partial r}\gamma(r,x),\ldots,\frac{\partial^L}{\partial r^L}\gamma(r,x)\right)'
$$
when $\gamma$ is $L$-times differentiable with respect to $r$ at $(r,x)$. Assume that the density of $R$ given $X=x$ is positive near zero for every support point $x$ of $X$,  that $\gamma_0^*$ is $L$-times continuously differentiable with respect to $r$ on a left neighborhood of $0$ and that 
$$
\gamma_0^*(R,X)=\mathbf{g}_L(R)'\delta_L(\gamma_0^*(0-,X)), \text{ for all } R\geq 0,
$$
where $\delta_L(\gamma_0^*(0-,x))\equiv\lim_{t\nearrow 0}\delta_L(\gamma_0^*(t,x))$. 
\end{assumption}

Assumption~\ref{ass: cfa} specifies a degree-\(L\) polynomial continuation of the untreated conditional mean in the running variable. Its coefficients may depend flexibly on covariates and are determined by the corresponding left derivatives at the cutoff. We call the identified representation of $ATE(\cdot )$ the extrapolation process. The following theorem gives the identification of the $ATE(\cdot )$ function.

\begin{theorem}\label{thm: iden1}
Under Assumption~\ref{ass: cfa}, 
$$
ATE(r) = \mathbb E[Y-\mathbf{g}_L(r)'\delta_L(\gamma_0^*(0-,X))\mid R=r]
$$
for every $r\geq 0$. 
\end{theorem}

Theorem~\ref{thm: iden1} suggests that the conditional mean of the unobserved counterfactual outcome, given covariates, could be approximated by the semi-parametric functional form condition stated in Assumption~\ref{ass: cfa}, once we can identify $\delta_L(\gamma_0^*(0-,X))$. The identification of $\delta_L(\gamma_0^*(0-,X))$ holds as long as $R$ has positive density just below the cutoff given every value of $X$.


The following corollary shows that Theorem ~\ref{thm: iden1} encompasses the extrapolation approach of ~\citet{Angrist/Rokkanen:2015} and, without covariates, the Taylor extrapolation approach of \citet{DiNardoLee2011}.

\begin{corollary} \label{prop: iden-simplify}
The following statements hold for every $r\geq 0$. 
     \begin{enumerate}
         \item When $L=0$, Assumption~\ref{ass: cfa} reduces to
         \begin{align*}
             \mathbb E[Y(0)\mid R=r,X]=\lim_{s \nearrow 0} \mathbb E[Y(0)\mid R=s,X],
         \end{align*}
         which is a one-sided boundary version of~\citet{Angrist/Rokkanen:2015}'s CIA condition described in~\eqref{eq: CIAassumption}. In this special case,  Theorem~\ref{thm: iden1} reduces to 
\begin{align*}
             ATE(r)=\mathbb E[Y-\lim_{s \nearrow 0} \mathbb E[Y\mid R=s,X]|R=r],
         \end{align*} 
         which is the corresponding one-sided version of Lemma~\ref{lemma: AK}.
         \item Without the covariate $X$, Assumption~\ref{ass: cfa} implies that 
         \begin{align*}
             \mathbb E[Y(0)\mid R=r]=\lim_{s \nearrow 0} \mathbb E[Y(0)\mid R=s]+ \cdots+\frac{r^L}{L!} \lim_{s \nearrow 0} \frac{\partial^L}{\partial s^L}\mathbb E[Y(0)\mid R=s],
         \end{align*}
         and Theorem~\ref{thm: iden1} reduces to 
 \begin{align*} 
        ATE(r)=\mathbb E[Y|R=r]-\left(\lim_{s \nearrow 0} \mathbb E[Y\mid R=s]+\cdots+\frac{r^L}{L!} \lim_{s \nearrow 0} \frac{\partial^L}{\partial s^L}\mathbb E[Y\mid R=s]\right).
        \end{align*}
       \end{enumerate}
\end{corollary}

The extrapolation process can also be averaged over a set of running variable values. Let $\mathcal A\subset [0,\infty)$ be a set with $\mathbb P(R\in\mathcal A)>0$ such as $\mathcal A=(0,c)$ for some $c>0$. Recall that $ATE(\mathcal A)\equiv\mathbb E[Y(1)-Y(0)\mid R\in\mathcal A]$. The following corollary follows directly from Theorem~\ref{thm: iden1}.

\begin{corollary}\label{lem: interval}
Suppose that Assumption~\ref{ass: cfa} holds. Then, for every Borel set $\mathcal A\subset[0,\infty)$ with $\mathbb P(R\in\mathcal A)>0$,
\begin{align*}
  ATE(\mathcal A)=\mathbb E\left[Y-\mathbf{g}_L(R)'\delta_L(\gamma_0^*(0-,X))\,\middle|\,R\in\mathcal A\right].  
\end{align*}
\end{corollary}

\subsection{Robustness to Classic RD Identification} \label{subsec: robustnessatcutoff}

Since the classic nonparametric RD identification of $ATE(0)=\mathbb E[Y(1)-Y(0)|R=0]$ does not rely on either the CIA condition in~\eqref{eq: CIAassumption} or its extension in Assumption~\ref{ass: cfa}, one would like an extrapolation process for $ATE(\cdot )$ to reach identification at the RD threshold (i.e., $r=0$) without invoking these two conditions. The extrapolation expression in~\citet{Angrist/Rokkanen:2015} does not enjoy such kind of robustness. Specifically, at $r=0$, the process in Lemma~\ref{lemma: AK} becomes
$$
\mathbb E[Y\mid  R=0]-\mathbb E\left[\mathbb E[Y\mid R < 0,X] |R=0\right],\label{eq: non robustness}
$$
which is not equal to $ATE(0)=\mathbb E[Y(1)-Y(0)|R=0]$ if CIA is not imposed.\footnote{For a simple example, suppose $\mathbb E[Y(0)|R,X]=b\cdot R$ for a $b\neq 0$.  Then $\mathbb E\left[\mathbb E[Y\mid R < 0,X] |R=0\right]=b\mathbb E\big[\mathbb E[R|X,R<0] | R=0\big]\neq 0 = \mathbb E[Y(0)|R=0].$ } 

In contrast, the extrapolation process in Theorem~\ref{thm: iden1} does not need Assumption~\ref{ass: cfa} to identify the ATE at the cutoff. Let
$$
\vartheta_L(r)\equiv\mathbb E\left[Y-\mathbf{g}_L(r)'\delta_L(\gamma_0^*(0-,X))\,\middle|\,R=r\right].
$$
Theorem~\ref{thm: iden1} states that $\vartheta_L(r)=ATE(r)$ under Assumption~\ref{ass: cfa}. The next theorem describes $\vartheta_L(r)$ when Assumption~\ref{ass: cfa} may fail. The two properties of the theorem demonstrate the robustness of $\vartheta_L(r)$ to classic threshold RD.

\begin{theorem}[Threshold robustness] \label{thm: robustness}
Suppose that $\delta_L(\gamma_0^*(0-,x))$ exists for every $x$ in the support of $X$.
\begin{enumerate}
\item If $\mathbb E[\gamma_0^*(0-,X)|R=0]=\mathbb E[\gamma_0^*(0,X)|R=0]$, $\vartheta_L(0)=ATE(0)$.
\item If, for some $\eta>0$ and every $x$ in the support of $X$, $\gamma_0^*(\cdot,x)$ is $L+1$ times continuously differentiable on $(-\eta,\eta)$ with $\left|\partial^{L+1}\gamma_0^*(t,x)/\partial t^{L+1}\right|\leq M(x)$ for $t\in(-\eta,\eta)$, and $\bar M\geq\sup_{0\leq s<\eta}\mathbb E[M(X)\mid R=s]<\infty$, then
$$
\left|\vartheta_L(r)-ATE(r)\right|\leq\frac{\bar M}{(L+1)!}\,r^{L+1}\qquad\text{for every } r\in[0,\eta).
$$
\end{enumerate}
\end{theorem}

Theorem~\ref{thm: robustness} establishes local robustness to
departures from exact continuation. At the cutoff,
$\vartheta_L(0)=ATE(0)$ under the condition at the cutoff in part~1,
even when the polynomial continuation restriction fails. The condition in part~1 holds, for example, when $\gamma_0^*(\cdot ,x)$ is continuous at zero for every $x$ in the support of $X$. Under the smoothness conditions in part~2, the discrepancy
is of order $r^{L+1}$ near zero. Thus, local accuracy depends on the
extrapolation distance and the magnitude of the
higher-order derivative.

The bound also helps assess the extrapolation range.
For a specified value of $\bar M$, researchers can compare the bound on the extrapolation error, $\bar M r^{L+1}/(L+1)!$, with an economically meaningful tolerance
or the magnitude of the estimated effect. Subject-matter
knowledge and observed-side behavior can inform candidate
values of $\bar M$, but cannot establish the derivative bound in the missing region without an additional restriction.

Related work uses smoothness restrictions to bound treatment
effects away from the RD cutoff. \citet{Dowd2020} constructs
extrapolation bounds and confidence regions using higher-order
derivative bounds, including in donut designs, while
\citet{Sun2023} studies partial identification under restrictions
on counterfactual variation, including conditional smoothness
and bounded departures from conditional independence.
\citet{Jooetal2026} impose Lipschitz restrictions on
potential-outcome means and distributions with respect to
the running variable to bound average and quantile treatment
effects in sharp RD designs. The bound in
Theorem~\ref{thm: robustness} uses a related smoothness argument
to characterize the local accuracy of our conditional
continuation functional when exact continuation fails.

\section{Estimation and Inference} \label{sec: est_inf}

This section considers the estimation and inference of $ATE(r)$ for $r>0$ based on Theorem \ref{thm: iden1}, using two local polynomial regressions. To obtain a tractable estimation procedure, we impose the additional varying-coefficient specification
\begin{equation}\label{eq:varying_coefficient_model}
 \gamma_0^*(R,X)=\mathbb{E}[Y(0)\mid R,X]=X'\tau(R)\mbox{ for negative $R$ near zero},
\end{equation}
where $X$ is a fixed-dimensional vector of covariate functions containing an intercept, and $\tau(t)$ is an unknown smooth coefficient function. The vector \(X\) may include transformations and interactions of the original covariates. Each coefficient is allowed to vary with the running variable, permitting the relationship between covariates and the untreated outcome to differ across values.\footnote{Throughout this section, the dimension of \(X\) is fixed. A richer collection of transformations and interactions can provide greater flexibility in covariate dependence. Allowing the basis dimension to increase with the sample size could further relax this restriction, but would require additional approximation and dimensional-growth conditions, including control of approximation errors in the derivatives at the cutoff. Such an extension is beyond the fixed-dimensional theory developed here and is possible using the framework of \cite{chernozhukov2022debiased}.} 

In the varying coefficient model, the right-hand side of Theorem \ref{thm: iden1} becomes 
\begin{equation}\label{eq:target_parameter_in_varying_coefficient_model}
\mathbb{E}\!\left[Y-X'\sum_{j=0}^L\frac{r^j}{j!}\tau^{(j)}(0-)\,\middle|\,R=r\right].
\end{equation}

This representation leads to a two-step estimation procedure.
The first step estimates the derivatives of the
coefficient function at the cutoff and uses them to construct the extrapolated
untreated conditional mean. The second step estimates the
conditional mean of the resulting adjusted outcome at the
target value. We first describe these steps and then express
the estimator in matrix form for the asymptotic analysis.

Let $K_1$ and $K_2$ denote the kernel functions,
$h_1$ and $h_2$ the bandwidths, and $p_1\geq L$ and $p_2\geq0$
the polynomial degrees used in the first and second regressions,
respectively.
Assume we have i.i.d. observations $(Y_i,R_i,X_i)_{i=1}^n$. 

\bigskip

\noindent {\bf Implementation Procedure:}
\begin{itemize}

\item[] {\bf Step 1 (Estimate the derivatives at the cutoff and construct the counterfactual mean)} 
Using untreated observations below the cutoff, fit a local polynomial regression of the outcome on the running variable, interacting every polynomial term with the covariate vector \(X_i\). Specifically, for a polynomial degree \(p_1\geq L\), let
\[
(\widehat a_0,\ldots,\widehat a_{p_1})
=
\arg\min_{a_0,\ldots,a_{p_1}}
\sum_{i:R_i<0}
K_1(R_i/h_1)
\left[
Y_i-
X_i'\sum_{j=0}^{p_1}\frac{R_i^j}{j!}a_j
\right]^2.
\]
The coefficient vector \(\widehat a_j\) estimates the \(j\)th derivative \(\tau^{(j)}(0-)\). 

For a target value \(r>0\) and covariate value \(x\), construct the extrapolated untreated conditional mean
\[
\widehat m_{0,L}(r,x)
=
x'\sum_{j=0}^{L}\frac{r^j}{j!}\widehat a_j.
\]
The fitting degree \(p_1\) and the extrapolation order \(L\) play different roles. The former determines the local approximation used to estimate the derivatives at the cutoff, whereas the latter determines which derivatives enter the counterfactual continuation. When \(p_1>L\), the higher-order terms enter the first regression but  do not enter the
extrapolation formula directly.

\item[] { \bf Step 2 (Estimate the mean adjusted outcome at the target value)} For each treated observation, form
\[
\widetilde Y_i=Y_i-\widehat m_{0,L}(R_i,X_i).
\]
At each target $r$, regress \(\widetilde Y_i\) on a polynomial of degree \(p_2\) in \((R_i-r)/h_2\), using observations with \(R_i\geq0\) and kernel weights \(K_2((R_i-r)/h_2)\). The fitted intercept is the treatment-effect estimator \(\widehat\theta(r)\). 

\end{itemize}

The second regression averages the adjusted outcome over the covariate distribution at the target value. It therefore accommodates changes in population composition across values of the running variable. Under the identification assumptions and the varying-coefficient specification, its population target approximates \(ATE(r)\).

Because the counterfactual adjustment is estimated in Step 1, inference must account for uncertainty from both regressions. The influence function below includes the sampling variation in the second regression and the contribution of estimating the derivatives at the cutoff in the first regression.

We now express the same two-step procedure in matrix notation using the scaled running variables $R/h_1$ and $(R-r)/h_2$. This normalization preserves the fitted values and makes the bandwidth dependence explicit in the asymptotic analysis. In the first regression, replacing $R^j/j!$ by $(R/h_1)^j/j!$ rescales the corresponding coefficient vector by $h_1^j$. The vector $\rho(R)$ below, together with the factor $h_1^{-L}$, converts these coefficients into the counterfactual continuation at $R$. Define
\begin{gather*}
 {Z_1}=X\otimes\mathbf{g}_{p_1}(R/{h_1}),\quad {Z_2}(r)=\mathbf{g}_{p_2}((R-r)/{h_2}),\\
 {W_1}=1\{R<0\}{K_1}(R/{h_1})/{h_1},\quad
 {W_2}(r)=1\{R\geq0\}{K_2}((R-r)/{h_2})/{h_2},\\
 \rho(t)=\left({h_1}^L,{h_1}^{L-1}t,\ldots,\frac{t^L}{L!},
                 \underbrace{0,\ldots,0}_{{p_1}-L}\right)'\mbox{ for }t\geq 0.
\end{gather*}
Define the population coefficients by
\begin{align*}
 \beta_1&=\mathbb{E}[{W_1}{Z_1}{Z_1}']^{-1}\mathbb{E}[{W_1}{Z_1}Y],\\
 \beta_2(r)&=\mathbb{E}[{W_2(r)}{Z_2(r)}{Z_2(r)}']^{-1}\mathbb{E}[{W_2(r)}{Z_2(r)}(Y-{h_1}^{-L}(X\otimes\rho(R))'\beta_1)].
\end{align*}
With these notations, the parameter of interest in~\eqref{eq:target_parameter_in_varying_coefficient_model} can be approximated by 
$$
\theta_0(r)=e_{p_2+1,1}'\beta_2(r),
$$
where $e_{k,j}$ is the $j$th coordinate vector in $\mathbb{R}^k$. 

Let $\mathbb{E}_n$ be the sample mean. Then we can express the two-step estimator by
\begin{align*}
 \widehat\beta_1&=\mathbb{E}_n[{W_1}{Z_1}{Z_1}']^{-1}\mathbb{E}_n[{W_1}{Z_1}Y],\\
 \widehat\beta_2(r)&=\mathbb{E}_n[{W_2(r)}{Z_2(r)}{Z_2(r)}']^{-1}
       \mathbb{E}_n[{W_2(r)}{Z_2(r)}(Y-{h_1}^{-L}(X\otimes\rho(R))'\widehat\beta_1)].
\end{align*}
The first-stage adjustment satisfies
$ h_1^{-L}(x\otimes\rho(t))'\widehat\beta_1
 =
 x'\sum_{j=0}^{L}\frac{t^j}{j!}\widehat a_j
 =
 \widehat m_{0,L}(t,x)$.
Thus, the matrix expressions implement the two regressions described above.
The resulting estimator is 
\begin{equation}\label{eq:estimation_Defin}
\widehat\theta(r)=e_{p_2+1,1}'\widehat\beta_2(r).
\end{equation}

The influence function for $\widehat\theta(r)$ can be written as 
\begin{align*}\label{eq:psi}
 \psi(r)
 &={W_2(r)} e_{p_2+1,1}'\mathbb{E}[{W_2(r)}{Z_2(r)}{Z_2(r)}']^{-1}{Z_2(r)}
       (Y-{h_1}^{-L}(X\otimes\rho(R))'\beta_1-{Z_2(r)}'\beta_2(r))\nonumber\\
 &\quad-{h_1}^{-L}e_{p_2+1,1}'\mathbb{E}[{W_2(r)}{Z_2(r)}{Z_2(r)}']^{-1}\mathbb{E}[{W_2(r)}{Z_2(r)}(X\otimes\rho(R))']\mathbb{E}[{W_1}{Z_1}{Z_1}']^{-1}{W_1}{Z_1}
       (Y-{Z_1}'\beta_1).
\end{align*}
We estimate this influence function by replacing $(\mathbb{E},\beta_1,\beta_2(r))$ with $(\mathbb{E}_n,\widehat\beta_1,\widehat\beta_2(r))$, and denote it by $\widehat\psi(r)$. 
Our proposed $(1-\alpha)$ confidence interval is
\begin{equation}\label{eq:confi_interval_Defin}
\left[\widehat\theta(r)-z_{1-\alpha/2}\left\{\frac{\mathbb{E}_n[\widehat\psi(r)^2]}{n}\right\}^{1/2},\quad
       \widehat\theta(r)+z_{1-\alpha/2}\left\{\frac{\mathbb{E}_n[\widehat\psi(r)^2]}{n}\right\}^{1/2}\right]
\end{equation}
where $z_{1-\alpha/2}$ is the $(1-\alpha/2)$ quantile of $N(0,1)$.

We impose the following conditions. 

\begin{assumption}\label{assumption:tuning}
The kernel functions ${K_1},{K_2}$ are bounded and nonnegative with a bounded support. The matrices
\[
 S_1 =\int_{u<0}{K_1}(u)\mathbf{g}_{p_1}(u)\mathbf{g}_{p_1}(u)'du,\quad
 S_2=\int{K_2}(u)\mathbf{g}_{p_2}(u)\mathbf{g}_{p_2}(u)'du
\]
are positive definite. The deterministic bandwidths satisfy
\begin{equation}\label{eq:rates}
 {h_1},{h_2}\rightarrow0,\quad n{h_1}^{2L+1},n{h_2}\rightarrow\infty,\mbox{ and }
 \frac{n({h_2}^{{p_2}+1}+{h_1}^{{p_1}+1-L})^2}{{h_2}^{-1}+{h_1}^{-(2L+1)}}\rightarrow0.
\end{equation}
\end{assumption}

\begin{assumption}\label{assumption:DGP}
There are some $\eta>0$ and some constants $0<c<C<\infty$ such that the following properties hold. 
\begin{enumerate}
\item  $
 \mathbb{E}[\|X\|^4\mid R=t]\leq C$, $\mathbb{E}[|Y|^4\mid R=t]\leq C$, and  $\mathbb{E}[\|X\|^4|Y-Z_1'\beta_1|^4\mid R=t]\leq C$ for $t\in(-\eta,r+\eta)$.
\item 
Define $\Sigma(t)=\mathbb{E}[XX'\{Y-X'\tau(t)\}^2\mid R=t]$ and $Q(t)=\mathbb{E}[XX'\mid R=t]$. Then 
$f_R(0-)$, $f_R(r)$, $\lambda_{\min}(Q(0-))$, $\|\mathbb{E}[X\mid R=r]\|$, $\lambda_{\min}(\Sigma(0-))$, and $\operatorname{Var}(Y-X'\sum_{j=0}^L\frac{r^j}{j!}\tau^{(j)}(0-)\mid R=r)$ are bounded away from zero.
\item On $(-\eta,0)$, the mappings $f_R$, $Q$, and $\Sigma$ are continuously differentiable. The coefficient function $\tau$ is $(p_1+1)$ times continuously differentiable. Also, $f_R(0-)$, $Q(0-), \Sigma(0-)$, and $\tau^{(p_1+1)}(0-)$ are finite.
\item On $(r-\eta,r+\eta)$, the mappings $f_R$ and $t\mapsto\mathbb{E}[X\mid R=t]$ and $t\mapsto\operatorname{Var}((Y,X')'\mid R=t)$ are continuously differentiable. The mapping 
\[
 t\mapsto\mathbb{E}\!\left[Y-X'\sum_{j=0}^L t^j\tau^{(j)}(0-)/j!\mid R=t\right]
\]
is $(p_2+1)$ times continuously differentiable on $(r-\eta,r+\eta)$.
\end{enumerate}
\end{assumption}

Theorem~\ref{theorem:asym_norm} below establishes the asymptotic validity of the confidence interval in~\eqref{eq:confi_interval_Defin}. 

\begin{theorem}\label{theorem:asym_norm}
Under the varying-coefficient specification~\eqref{eq:varying_coefficient_model} and Assumptions~\ref{ass: cfa}-\ref{assumption:DGP}, 
$$\sqrt n(\mathbb{E}_n[\widehat\psi(r)^2])^{-1/2}(\widehat\theta(r)-ATE(r))\rightarrow_d N(0,1)$$ for every $r>0$.
\end{theorem}

The bandwidth conditions in Assumption~\ref{assumption:tuning} are satisfied, for example, if $L=1$, $p_1=2$, $p_2=1$, $h_1\propto n^{-1/\kappa}$, $h_2\propto n^{-1/5}$ for any $3<\kappa <7$. We used $\kappa=5,5.5,6$ in the simulations and  $\kappa=5.5$ and $6$ in the empirical application.

\section{Extension to Fuzzy RD}\label{sec: fuzzy RD}

Now we consider the fuzzy RD design where the treatment take-up decision $W$ is only partially influenced by the running variable $R$. Specifically, define the fuzzy RD model as
\begin{align*}
    Y&=Y(1)W+Y(0)(1-W)\\
    W&=W(1)D+W(0)(1-D)\\
    D&=1\{R\geq 0\},
\end{align*}
where random variables $W(0)$ and $W(1)$ are binary potential treatment take-up decisions without and with the running variable passing the treatment eligibility cutoff. The classic RD literature is interested in identifying
\begin{align*}
    LATE(0)=\mathbb E[Y(1)-Y(0)|W(1)-W(0)=1, R=0],
\end{align*}
which is the local average treatment effect of compliers (i.e., individuals with $W(1)=1$ and $W(0)=0$) at the running variable cutoff zero. 

Consider extrapolating the local average treatment effect away from the cutoff. For a pre-determined constant $r \geq 0$, we are interested in identifying
\begin{align*}
    r \mapsto LATE(r)=\mathbb E[Y(1)-Y(0)|W(1)-W(0)=1, R=r].
\end{align*}
We consider the following assumption.  

\begin{assumption} \label{ass: iden-FRD} 
\begin{enumerate}
    \item $\mathbb P[W(1)-W(0)=1| R]>0$ and $\mathbb P[W(1)-W(0)=-1| R]=0$ a.s.
    \item \label{ass: cfa2} Assumption~\ref{ass: cfa} holds for $\gamma^*_0(R,X)=\mathbb E[Y(W(0))\mid R,X]$ with order $L$ and for $\eta^*_0(R,X)=\mathbb E[W(0)\mid R,X]$ with order $K$, where $L$ and $K$ are pre-determined non-negative integers; that is, for all $R\geq 0$, 
    \begin{align*}
        \mathbb E[Y(W(0))\mid R,X]=\mathbf{g}_L(R)'\delta_L(\gamma^*_0(0-,X)), \ \mathbb E[W(0)\mid R,X]=\mathbf{g}_K(R)'\delta_K(\eta^*_0(0-,X)).
    \end{align*}  
\end{enumerate}
\end{assumption}
The first part of the assumption states the usual relevance and monotonicity conditions of fuzzy RD. The second part generalizes the semi-parametric functional form condition in Assumption~\ref{ass: cfa}, since both $Y(W(d))$ and $W(d)$, for $d=0,1$, can be viewed as potential outcomes with respect to potential values of the random variable $D=1(R\geq 0)$. The next theorem extends the identification strategy discussed in Theorem~\ref{thm: iden1} from the sharp RD case to the fuzzy RD case. The proof is similar to that of Theorem~\ref{thm: iden1}, and is omitted.  

\begin{theorem} \label{thm: iden-late}
Suppose Assumption~\ref{ass: iden-FRD} holds. Then, for every $r\geq 0$,
$$
LATE(r)=\frac{\mathbb E\left[Y-\mathbf{g}_L(r)'\delta_L(\gamma_0^*(0-,X))\mid R=r\right]}{\mathbb E\left[W-\mathbf{g}_K(r)'\delta_K(\eta_0^*(0-,X))\mid R=r\right]}.
$$
\end{theorem}
    
As in the sharp RD case, when $L=K=0$, our proposed identification strategy in Theorem \ref{thm: iden-late} is a one-sided boundary version of~\citet{Angrist/Rokkanen:2015}'s extrapolation for the local average treatment effect based on their generalized CIA, $\left(Y(1), Y(0), W(1), W(0) \right)\indep R\mid X$.

\section{Monte Carlo Simulation} \label{sec: mc}

\begin{figure}[t]
    \centering
    \includegraphics[width=0.95\linewidth]{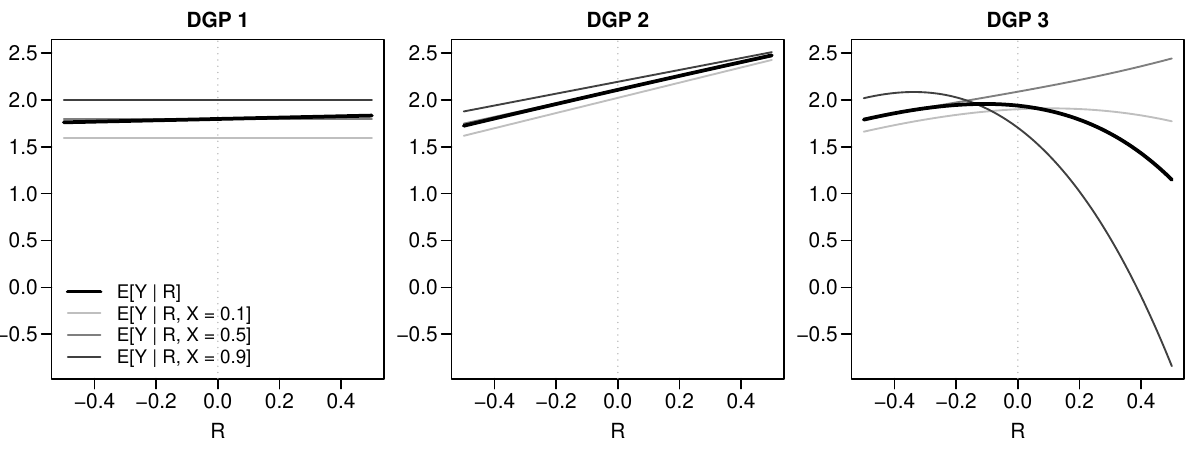}
    \caption{Simulation Designs}
    \label{fig: simuDGP}
    \begin{minipage}{0.95\textwidth} \scriptsize
    Note: The outcome equations are DGP 1: $Y = 1.541 + 0.513X + u$; DGP 2: $Y = 2.001 + 0.832R + 0.214X - 0.221RX + u$; DGP 3: $Y = 1.765 - 0.483R - 1.809R^2 - 0.679R^3 + 1.538X - 1.785X^2 + 7.566RX - 10.830RX^2 + 12.417R^2X - 17.072R^2X^2 + 5.341R^3X - 7.142R^3X^2 + u$. They follow functional forms estimated from the treated subsample of the empirical data in Section~\ref{sec: app}, with $Y$ being the second-year GPA in the empirical data, $R$ the first-year GPA minus the probation GPA cutoff, and $X$ the high school grade percentile divided by 100.
    \end{minipage}
\end{figure}

In this section, we carry out Monte Carlo simulations to demonstrate the finite-sample performance of the proposed extrapolation method. We consider three data generating processes (DGPs). For all of them, we simulate i.i.d.\ data following
\begin{align*}
  & R \sim  N(-1,1), \ X =\Phi(0.5R+\varepsilon), \varepsilon \sim N(0,1), \ u \sim N(0,0.25),
\end{align*}
where $\Phi(\cdot )$ is the standard normal cumulative distribution function and $R$, $\varepsilon$, and $u$ are independent. The outcome equation follows functional forms estimated from the empirical data in Section~\ref{sec: app}. For each DGP, the outcome equation is fitted from regressing $Y$ on the interaction of $(1 \ R \cdots \ R^a)$ and $(1 \ X \cdots \ X^{b})$, where the outcome $Y$, the running variable $R$, and the covariate $X$ are from the empirical data. We set $(a,b)=(0,1)$ for DGP 1, $(1,1)$ for DGP 2, and $(3,2)$ for DGP 3. In all DGPs, the outcome equation is the same on both sides of the cutoff, so $ATE(\cdot )=0$. Figure~\ref{fig: simuDGP} plots the outcome equations, with the specific functional form of each DGP stated in the note.

Under each DGP, we examine the small sample performance of the proposed estimation and inference in \eqref{eq:estimation_Defin} and \eqref{eq:confi_interval_Defin}, where $L=1$ is the polynomial order used in Assumption 1. We use the local quadratic estimator $\widehat\beta_1$ in Step 1 ($p_1=2$) and the local linear estimator $\widehat\beta_2(r)$ in Step 2 ($p_2=1$), with the Epanechnikov kernel used in both steps. The Step 1 bandwidth $h_1$ is the MSE-optimal bandwidth of a local quadratic regression on the untreated side, computed by \texttt{rdbwselect} in the \texttt{rdrobust} package in R, multiplied by $n^{1/7-1/\kappa}$ with $\kappa=5, 5.5, 6$. The Step 2 bandwidth $h_2$ is the MSE-optimal bandwidth for each $r$ computed by the \texttt{nprobust} package in R. Both steps are carried out without bias correction. We compare the performance of $\widehat\theta(r)$ with the proposal of \citet{Angrist/Rokkanen:2015}, whose Step 1 is the linear regression of $Y$ on $(1,X)$, computed among the $-2 \leq R < 0$ subsample for all DGPs, followed by the same Step 2 as the proposed estimator $\widehat\theta(r)$. 

\begin{table}[t] \centering 
  \caption{MAD and MSE of AR-CIA and the Proposed Estimator }
  \label{tab: simu1}
\begin{tabular}{@{\extracolsep{3pt}} ccccccccc}
\\[-1.8ex]\hline
\hline \\[-1.8ex]
 &  \multicolumn{4}{c}{MAD} & \multicolumn{4}{c}{MSE} \\
 \cline{2-5} \cline{6-9}
  &AR-CIA   & \multicolumn{3}{c}{Proposed} & AR-CIA & \multicolumn{3}{c}{Proposed}\\
 & & $\kappa=5$ & $\kappa=5.5$ & $\kappa=6$ &  & $\kappa=5$ & $\kappa=5.5$ & $\kappa=6$  \\
  & (1) & (2) & (3) & (4) & (5) & (6) & (7) & (8) \\
\hline \\[-1.8ex]
&\multicolumn{4}{l}{Panel A:  DGP 1} & \\
n=1000 & 0.063 & 0.233 & 0.208 & 0.193 & 0.007 & 0.114 & 0.088 & 0.072 \\ 
n=2000 & 0.044 & 0.163 & 0.146 & 0.134 & 0.004 & 0.053 & 0.042 & 0.035 \\ 
n=4000 & 0.030 & 0.109 & 0.095 & 0.087 & 0.002 & 0.024 & 0.018 & 0.015 \\ 
&\multicolumn{4}{l}{Panel B:  DGP 2}&\\
n=1000 & 0.836 & 0.236 & 0.211 & 0.195 & 0.724 & 0.117 & 0.091 & 0.074 \\ 
n=2000 & 0.839 & 0.164 & 0.147 & 0.135 & 0.724 & 0.054 & 0.043 & 0.036 \\ 
n=4000 & 0.839 & 0.110 & 0.096 & 0.088 & 0.721 & 0.025 & 0.018 & 0.015 \\ 
&\multicolumn{4}{l}{Panel C:  DGP 3}&\\
n=1000 & 0.420 & 0.422 & 0.405 & 0.397 & 0.228 & 0.368 & 0.328 & 0.310 \\ 
n=2000 & 0.411 & 0.347 & 0.337 & 0.335 & 0.204 & 0.247 & 0.225 & 0.217 \\ 
n=4000 & 0.405 & 0.295 & 0.293 & 0.299 & 0.192 & 0.181 & 0.174 & 0.175 \\ 
\hline \\[-1.8ex]
\end{tabular}
\begin{minipage}{0.9\textwidth} \scriptsize
    Note: Simulations are carried out 1000 times. MAD is the mean absolute deviation and MSE the mean squared error of the estimates from the true $ATE(r)$, which is $0$. MAD and MSE are averaged across $r\in\{0,0.25,0.5\}$. 
    \end{minipage}
\end{table}

Under DGP 1, both~\citet{Angrist/Rokkanen:2015} and our proposed estimator are correctly specified. Under DGP 2, only our proposed estimator is correctly specified. Under DGP 3, both estimators are mis-specified. Table~\ref{tab: simu1} reports the Mean Absolute Deviation (MAD) as well as the Mean Squared Error (MSE) of the two estimators for $ATE(r)$, averaged across simulations and $r$ grids of $\{0, 0.25, 0.5\}$. As expected, the parametric~\citet{Angrist/Rokkanen:2015} estimator \textit{AR-CIA} has a much smaller MAD and MSE than our proposed semi-parametric estimator when both are correctly specified (DGP 1), while our proposed estimator performs much better when it is the only one that is correctly specified (DGP 2). Under
DGP 3, when both are mis-specified, the proposed estimator has a smaller MAD and MSE than AR-CIA with all $\kappa$ choices when the sample size is large (both $n=2000$ and $4000$ for MAD and $n=4000$ for MSE). For the proposed estimator, a smaller $\kappa$ implies a smaller Step 1 bandwidth, hence a smaller Step 1 effective sample size and a larger variance in the Step 1 estimator. Under DGP 3, the outcome equation is cubic in $R$, so the local quadratic Step 1 regression has a smoothing bias that a smaller bandwidth reduces. We see this bias and variance tradeoff in MAD and MSE when $n=4000$: $\kappa=6$ gives a larger MAD, and $\kappa=5$ a larger MSE, than $\kappa=5.5$, although the differences are small. With $n=1000$ and $2000$, the larger variance dominates, and MAD and MSE decrease as $\kappa$ increases. Under DGPs 1 and 2, the Step 1 regression nests the outcome equation, the Step 1 estimator has no bias for a smaller $\kappa$ to reduce, and both MAD and MSE decrease as $\kappa$ increases.

To further illustrate the threshold robustness of the proposed estimator, Table~\ref{tab: simu2} reports the coverage of the 95\% confidence intervals for the three choices of $\kappa$. Instead of averaging over $r$ grids of $\{0, 0.25, 0.5\}$, Table~\ref{tab: simu2} reports the coverage separately for each value of $r$. Columns (1)-(4) are for ATE$(0)$, which is right at the cutoff, while columns (5)-(8) (resp.\ columns (9)-(12)) are for ATE$(0.25)$ (resp.\ ATE$(0.5)$). We see that both AR-CIA and the proposed estimator have close to nominal 95\% coverage when correctly specified. When mis-specified, AR-CIA has very low coverage. Our proposed estimator, although mis-specified under DGP 3, still has close to nominal coverage for $ATE(0)$ at the cutoff, and coverage (sometimes far) better than AR-CIA away from the cutoff, although its coverage also falls below the nominal level away from the cutoff due to the extrapolation error from mis-specification. This corresponds to the threshold robustness property that we discussed in Theorem~\ref{thm: robustness}. Under DGP 3, away from the cutoff, a smaller $\kappa$ gives higher coverage, through wider confidence intervals and a slightly smaller bias.

\clearpage 

\begin{landscape}
\begin{table}[!htbp] \centering
  \caption{Coverage of the 95\% Confidence Intervals}
  \label{tab: simu2}
\begin{tabular}{@{\extracolsep{1pt}} cccccccccccccccc}
\\[-1.8ex]\hline
\hline \\
& \multicolumn{4}{c}{$r=0$} & \multicolumn{4}{c}{$r=0.25$} & \multicolumn{4}{c}{$r=0.5$}\\
\cline{2-5} \cline{6-9} \cline{10-13}
 & AR-CIA & \multicolumn{3}{c}{Proposed}  & AR-CIA & \multicolumn{3}{c}{Proposed} & AR-CIA & \multicolumn{3}{c}{Proposed}  \\
 &  & $\kappa=5$ & $\kappa=5.5$ & $\kappa=6$ &  & $\kappa=5$ & $\kappa=5.5$ & $\kappa=6$  &  & $\kappa=5$ & $\kappa=5.5$ & $\kappa=6$ \\
  & (1) & (2) & (3) & (4) & (5) & (6) & (7) & (8) & (9) & (10) & (11) & (12) \\
\hline \\
&\multicolumn{12}{l}{Panel A: DGP 1}\\
n=1000 & 0.910 & 0.926 & 0.927 & 0.927 & 0.942 & 0.928 & 0.937 & 0.932 & 0.939 & 0.928 & 0.937 & 0.940 \\ 
n=2000 & 0.923 & 0.927 & 0.931 & 0.926 & 0.935 & 0.945 & 0.934 & 0.935 & 0.946 & 0.945 & 0.939 & 0.938 \\ 
n=4000 & 0.928 & 0.942 & 0.942 & 0.942 & 0.956 & 0.959 & 0.953 & 0.949 & 0.955 & 0.958 & 0.953 & 0.952 \\ 
&\multicolumn{12}{l}{Panel B: DGP 2}\\
n=1000 & 0.007 & 0.926 & 0.928 & 0.926 & 0.000 & 0.926 & 0.931 & 0.934 & 0.000 & 0.929 & 0.936 & 0.936 \\ 
n=2000 & 0.000 & 0.927 & 0.930 & 0.932 & 0.000 & 0.946 & 0.933 & 0.933 & 0.000 & 0.945 & 0.938 & 0.937 \\ 
n=4000 & 0.000 & 0.943 & 0.941 & 0.941 & 0.000 & 0.960 & 0.953 & 0.948 & 0.000 & 0.963 & 0.953 & 0.949 \\ 
&\multicolumn{12}{l}{Panel C: DGP 3}\\
n=1000 & 0.132 & 0.930 & 0.932 & 0.934 & 0.325 & 0.899 & 0.886 & 0.865 & 0.697 & 0.775 & 0.726 & 0.651 \\ 
n=2000 & 0.015 & 0.931 & 0.933 & 0.934 & 0.066 & 0.890 & 0.876 & 0.846 & 0.557 & 0.691 & 0.585 & 0.492 \\ 
n=4000 & 0.001 & 0.949 & 0.946 & 0.944 & 0.006 & 0.874 & 0.833 & 0.773 & 0.320 & 0.579 & 0.424 & 0.299 \\ 
\hline \\
\end{tabular}
\begin{minipage}{1.25\textwidth} \scriptsize
    Note: Simulations are carried out 1000 times. The table reports the coverage of the 95\% confidence intervals in~\eqref{eq:confi_interval_Defin}, with the standard error from the estimated influence function. The estimators are as described in the text.
    \end{minipage}
\end{table}
\end{landscape}

\section{Empirical Application} \label{sec: app}
\citet{lindoetal:2010} use a sharp RD design to study the effect of college academic probation using data from a large Canadian university. They find that placing students on academic probation after the first year discourages students from returning to school, but those who stay see improved academic performance. Due to limitations of classic RD identification, empirical findings of \citet{lindoetal:2010} are limited to marginal students whose first-year GPA equals the probation cutoff. In this section, we extend the analysis and examine the effect of academic probation on treated students in general. We find that academic probation increases the probability of leaving university for every first-year GPA within half a grade point below the cutoff, while the positive impact of academic probation on the second-year GPA is statistically significant only for students with a first-year GPA no more than about 0.2-0.25 points below the probation cutoff. Our analysis illustrates how ATE extrapolation could complement classic threshold RD identification in empirical studies.

\begin{figure}
    \centering
    \includegraphics[width=0.9\linewidth]{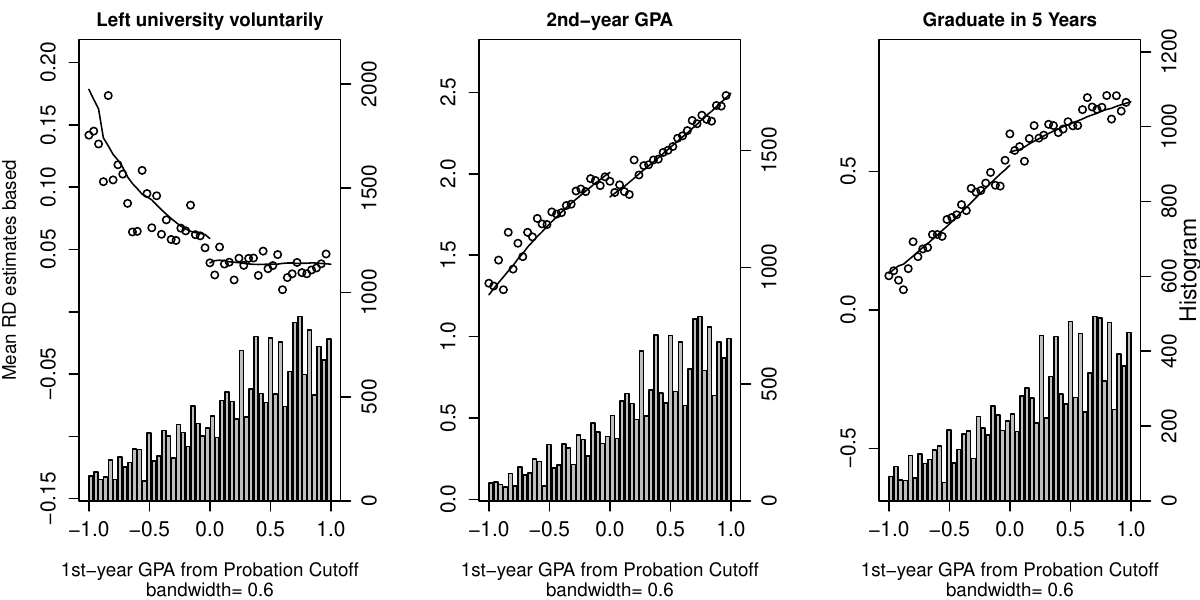}
    \caption{Mean RD Analysis}
    \label{fig: app1}
    \begin{minipage}{0.85\textwidth} \scriptsize
    Note: The top part of each graph reports mean RD regression results with respect to each outcome variable. All local linear regressions use the uniform kernel and a bandwidth of 0.6, following the choices in \citet{lindoetal:2010}. The bottom part of each graph reports a histogram of the estimation sample.
    \end{minipage}
\end{figure}

Figure~\ref{fig: app1} applies the mean RD analysis of \citet{lindoetal:2010} to three outcomes: the decision of leaving university voluntarily after the first year, the second-year GPA conditional on staying in school, and whether a student graduates in five years. The running variable is the first-year GPA minus the probation GPA cutoff. Solid lines in Figure~\ref{fig: app1} report the estimated average outcomes as a function of the normalized GPA. The observed discontinuity at the cutoff zero represents the ATE of academic probation for students at the probation GPA cutoff. The effect is statistically significant for the first two outcomes and marginally statistically significant for the third. 

As discussed earlier, we are interested in learning the effect of college academic probation on treated students in general, not only those at the probation GPA cutoff. To extrapolate ATE away from the RD cutoff, both~\citet{Angrist/Rokkanen:2015} and our proposed method use conditioning covariates. Since \citet{lindoetal:2010} find that the effect of academic probation varies with a student's high school grade percentile, gender, and native language, we use all these variables in the analysis. Besides, we include the number of credits attempted in the first year and an indicator for Campus 1, because student characteristics vary across the campuses of the university. Specifically, the covariate vector $X$ of this application consists of the high school grade percentile, the number of credits attempted in the first year, and indicators of English as the native language, female, and Campus 1. Note that in this application, the treatment indicator is defined as $D=1\{R< 0\}$ as students whose first-year GPA is below the cutoff are placed on probation. Unlike in the previous sections, the treated side is thus below the cutoff, and $\mathbb E[Y(0)|R=r]$ is extrapolated from $r\geq 0$ to $r<0$. 

\begin{figure}
    \centering
    \includegraphics[width=0.99\linewidth]{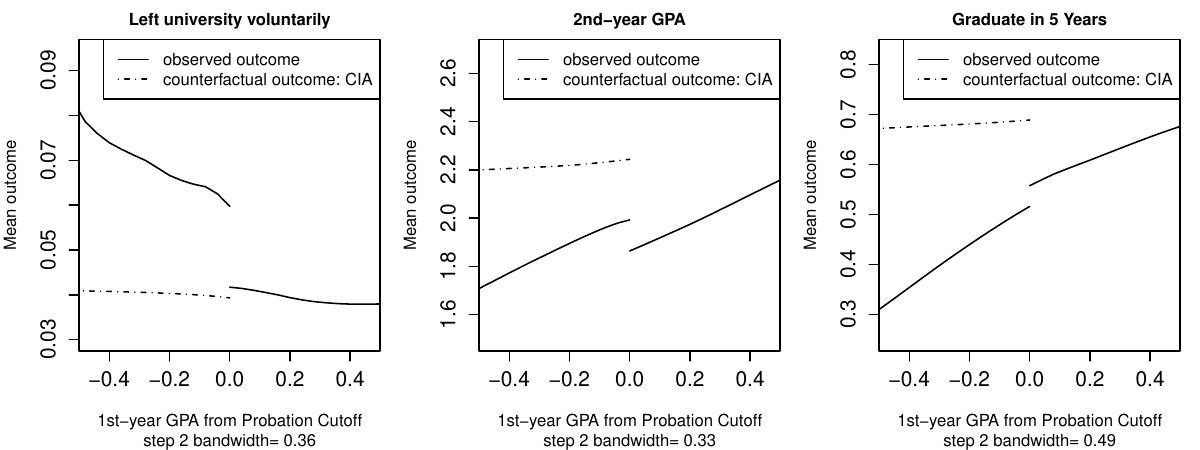}
    \caption{Extrapolating Using AR-CIA}
    \label{fig: appCIA}
    \begin{minipage}{0.99\textwidth} \scriptsize
    Note: All local linear regressions use the Epanechnikov kernel, no bias correction, and one bandwidth for each curve that minimizes the integrated MSE, computed by the \texttt{nprobust} package in R, over $[-0.5,0]$ for the observed and counterfactual curves below the cutoff and over $[0,0.5]$ for the observed curve above it. The Step 2 bandwidth of the counterfactual curve is reported below each graph. The parametric extrapolation following~\citet{Angrist/Rokkanen:2015} uses the subsample of untreated students with a first-year GPA from the probation cutoff to 1.3 points above it. The graphs show first-year GPAs within 0.5 points of the probation cutoff. 
    \end{minipage}
\end{figure}

Figure~\ref{fig: appCIA} illustrates why the extrapolation strategy of~\citet{Angrist/Rokkanen:2015} is not suitable for this empirical application. In each graph of Figure~\ref{fig: appCIA}, the solid lines are local linear estimates of $\mathbb E[Y(1)|R=r]$ for $r<0$ and $\mathbb E[Y(0)|R=r]$ for $r\geq0$ obtained using observed data. The dot-dashed lines report local linear estimates of $\mathbb E[Y(0)|R=r]$ for $r<0$ using counterfactual data generated based on~\citet{Angrist/Rokkanen:2015}'s CIA condition. If the CIA condition holds, the extrapolated $\mathbb E[Y(0)|R=r]$ line and the observed $\mathbb E[Y(0)|R=r]$ line should be close to each other at the running variable cutoff. It is clear from Figure~\ref{fig: appCIA} that the CIA condition does not hold for two of the three outcomes. At the cutoff, the extrapolated line is far above the observed one for the second-year GPA and the probability of graduating in five years outcomes, while for leaving university the two lines nearly coincide.

\begin{figure}
    \centering
    \includegraphics[width=0.95\linewidth]{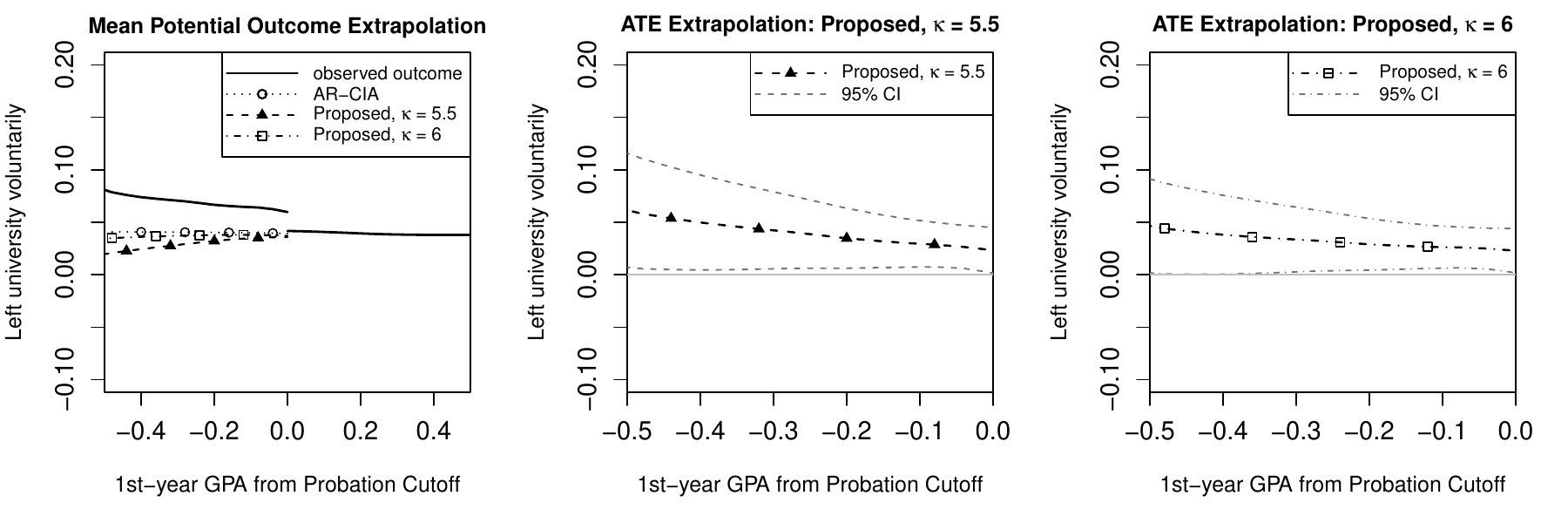}
    \caption{The Effect of Academic Probation on the Decision of Leaving University Voluntarily}
    \label{fig: app2}
    \begin{minipage}{0.95\textwidth} \scriptsize
    Note: The Step 1 bandwidth of the proposed estimator is the MSE-optimal bandwidth of a local quadratic regression on the untreated side, computed by the $\texttt{rdrobust}$ package in R, multiplied by an under-smoothing factor $n^{1/7-1/\kappa}$ with $\kappa=5.5$ (middle graph) and $\kappa=6$ (right graph), where $n$ is the sample size. Step 2 uses the local linear regression without bias correction, with the bandwidth that minimizes the integrated MSE over $[-0.5,0]$ computed by the \texttt{nprobust} package in R. Both steps use the Epanechnikov kernel. Pointwise 95\% confidence intervals are constructed as in \eqref{eq:confi_interval_Defin}, with the standard error from the estimated influence function.
    \end{minipage}
\end{figure}

Next, we carry out ATE extrapolation using our proposed extrapolation method and contrast the results with~\citet{Angrist/Rokkanen:2015}. Following the simulation section, in Step 1 we extrapolate linearly from a local quadratic regression with covariates $X$ entering linearly (i.e., $L=1$ and $p_1=2$) with under-smoothing parameter $\kappa=5.5$ or $\kappa=6$. In Step 2, we use local linear regression without bias correction ($p_2=1$) and the bandwidth that minimizes the integrated MSE over $[-0.5,0]$ computed by the \texttt{nprobust} package in $R$. These choices are consistent with the bandwidth conditions of Assumption 2. 

Figure~\ref{fig: app2} examines the effect of academic probation after the first year of college on the decision of leaving college voluntarily. The left graph reports conditional means of potential outcomes. The solid black lines are local linear estimates for $\mathbb E[Y(1)|R=r]$,  $r< 0$, and $\mathbb E[Y(0)|R=r]$, $r\geq 0 $, using observed data. The dotted line with circles, the dashed line with triangles, and the dot-dashed line with squares, report counterfactual estimates of $\mathbb E[Y(0)|R=r]$, $r<0$, generated by AR-CIA and by the proposed extrapolation method with $\kappa=5.5$ and $\kappa=6$ respectively. The middle and right graphs plot the extrapolated $ATE(\cdot )$ estimates and $95\%$ confidence intervals of the proposed method. Academic probation increases a student's probability of dropping out after the first year. The further the student's first-year GPA is below the probation cutoff, the larger the impact. The extrapolated ATE is statistically significant at every first-year GPA shown, including the cutoff, for both values of $\kappa$. If $\kappa=5$ is used, however, the smaller Step 1 bandwidth increases the estimation error, and the effect on leaving university is statistically significant only between 0.04 and 0.12 points below the cutoff.

\begin{figure}
    \centering
    \begin{center}
        (a) The Effect of Academic Probation on the Second-year GPA
    \end{center}
    \includegraphics[width=0.95\linewidth]{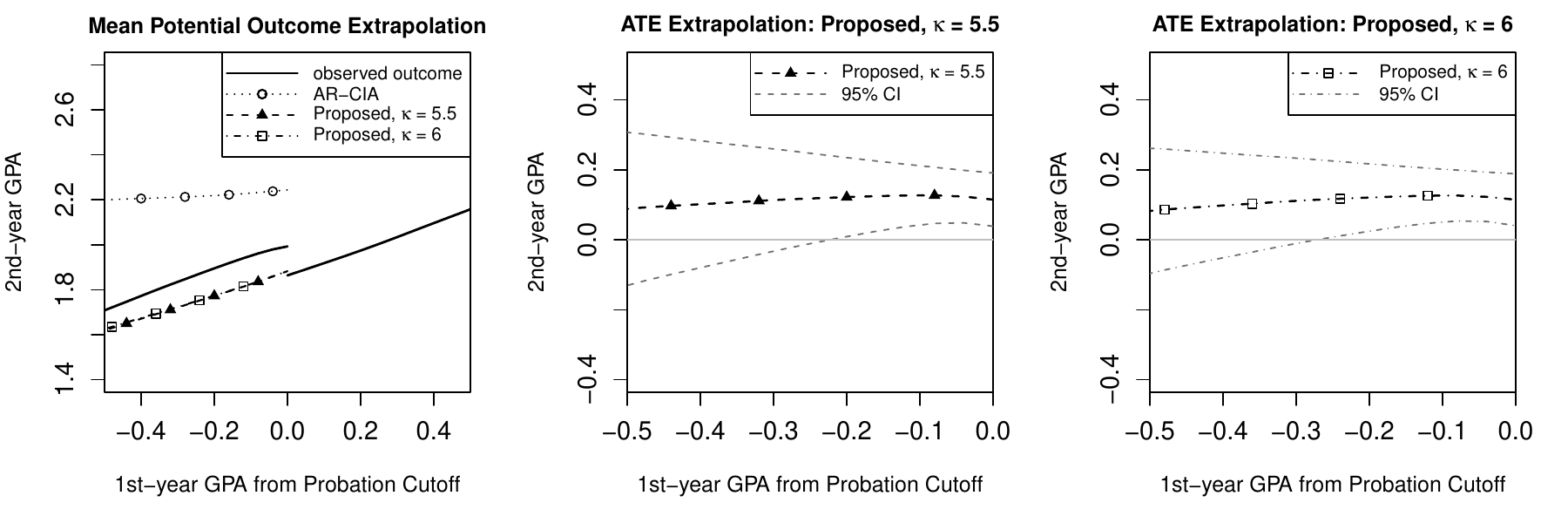}
    \begin{center}
        (b) The Effect of Academic Probation on the Probability of Graduating in Five Years
    \end{center}
    \includegraphics[width=0.95\linewidth]{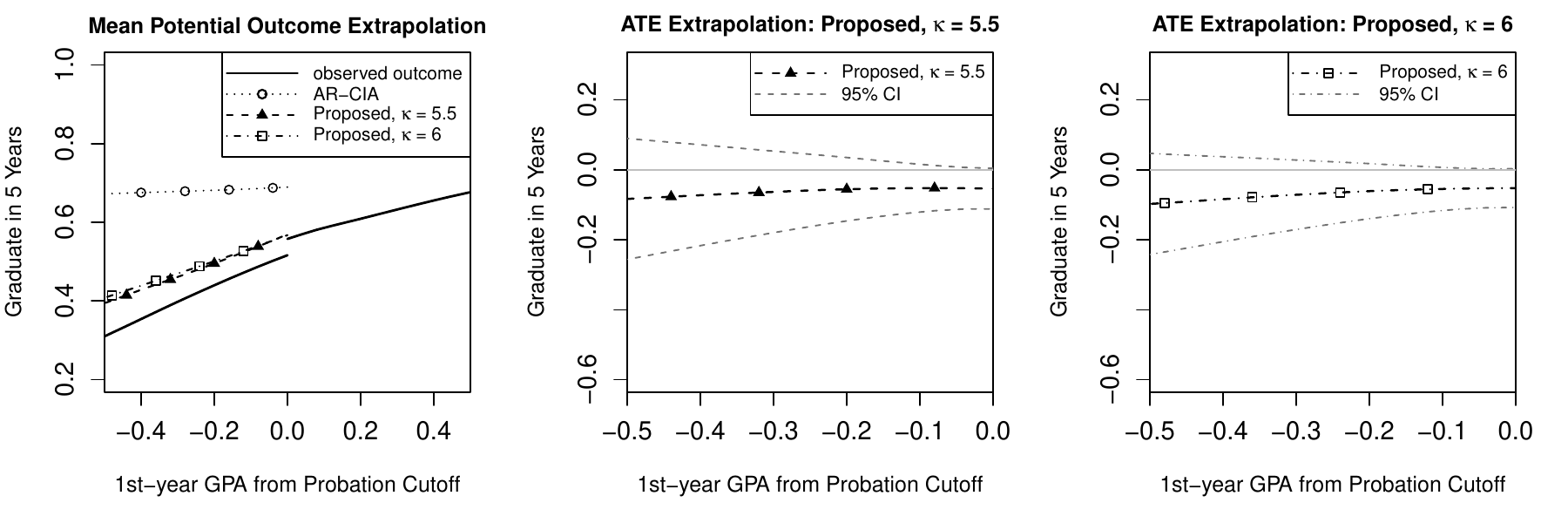}
    \caption{The Effect of Academic Probation -- Continued}
    \label{fig: app3}
        \begin{minipage}{0.95\textwidth} \scriptsize
    Note: The Step 1 bandwidth of the proposed estimator is the MSE-optimal bandwidth of a local quadratic regression on the untreated side, computed by the $\texttt{rdrobust}$ package in R, multiplied by an under-smoothing factor $n^{1/7-1/\kappa}$ with $\kappa=5.5$ (middle graphs) and $\kappa=6$ (right graphs), where $n$ is the sample size. Step 2 uses the local linear regression without bias correction, with the bandwidth that minimizes the integrated MSE over $[-0.5,0]$ computed by the \texttt{nprobust} package in R. Both steps use the Epanechnikov kernel. Pointwise 95\% confidence intervals are constructed as in \eqref{eq:confi_interval_Defin}, with the standard error from the estimated influence function.
    \end{minipage}
\end{figure}

Figure~\ref{fig: app3} carries out the extrapolation exercise for the other two outcomes. The extrapolation of~\citet{Angrist/Rokkanen:2015} does not work in either case, as it assigns students far below the cutoff the counterfactual second-year GPA (resp.\ counterfactual probability of graduating in five years) of students with the same covariates whose first-year GPA is between the cutoff and 1.3 points above it, whereas the observed second-year GPA (resp.\ observed probability of graduating in five years) increases steeply with the first-year GPA on both sides of the cutoff. On the other hand, the extrapolated and observed $\mathbb E[Y(0)|R=r]$ lines in the left graphs of Figures~\ref{fig: app2} and~\ref{fig: app3} are close to each other at the probation GPA cutoff, reflecting the threshold robustness of the proposed method.

Figure~\ref{fig: app3} shows that, conditional on staying in college, being placed on academic probation has a positive impact on a student's second-year GPA. The effect is statistically significant if the student's first-year GPA is not very far from the probation cutoff, which is 1.5 for both Campuses 1 and 2, and 1.6 for Campus 3. The estimated effect is between 0.11 and
0.13 within 0.3 points of the cutoff and somewhat smaller further away, while its standard error more than doubles over this range. As a result, the effect becomes statistically insignificant if the first-year GPA is more than about 0.2 points ($\kappa=5.5$) or 0.25 points ($\kappa=6$) below the probation cutoff. In contrast, for both values of $\kappa$, the proposed estimator gives a negative effect of academic probation on the probability of graduating in five years at all first-year GPA values shown, but none of these estimates is statistically significant.

\clearpage
\section*{Declaration of AI use}
During the preparation of this work, the authors used ChatGPT (OpenAI) and Claude (Anthropic) to assist in language editing, mathematical derivations and proof checking, coding, and reference verification. The authors take full responsibility for reviewing and verifying all mathematical arguments, references, and other content in the final manuscript.

\bibliography{mybib}

@article{chernozhukov2022debiased,
  title={Debiased machine learning of global and local parameters using regularized Riesz representers},
  author={Chernozhukov, Victor and Newey, Whitney K and Singh, Rahul},
  journal={The Econometrics Journal},
  volume={25},
  number={3},
  pages={576--601},
  year={2022},
  publisher={Oxford University Press}
}

@unpublished{Dowd2020,
  author = {Dowd, Connor},
  title  = {Donuts and Distant {LATEs}: Derivative Bounds for {RD} Extrapolation},
  year   = {2020},
  note   = {Working paper, March 5},
  url    = {https://codowd.com/public/Extrapolation.pdf}
}

@unpublished{Jooetal2026,
  author = {Joo, Sukyung and Kim, Beomsu and Lee, Siyoung
            and Lee, Sungwon},
  title  = {Sensitivity Analysis in Sharp Regression
            Discontinuity Designs},
  year   = {2026},
  note   = {Working paper, Sogang University, November 16}
}

@misc{deaner2025extrapolation,
  title={Extrapolation in Regression Discontinuity Design Using Comonotonicity},
  author={Deaner, Ben and Kwon, Soonwoo},
  note={{arXiv}:2507.00289},
  year={2025}
}

@article{Okamoto2026,
  author  = {Okamoto, Yuta},
  title   = {Joint Inference for the Regression Discontinuity Effect
             and Its External Validity},
  journal = {Journal of Applied Econometrics},
  year    = {2026},
  volume  = {41},
  number  = {5},
  pages   = {627--640},
  doi     = {10.1002/jae.70063}
}

@article{Hsu_Shen:2020,
  title={Testing treatment effect heterogeneity in regression discontinuity designs},
  author={Hsu, Yu-Chin and Shen, Shu},
  journal={Journal of Econometrics},
  volume={208},
  number={2},
  pages={468-486},
  year={2019},
}

@article{DongLewbel,
  title={Identifying the effect of changing the policy threshold in regression discontinuity models},
  author={Dong, Yingying and Lewbel, Arthur},
  journal={Review of Economics and Statistics},
  volume={97},
  number={5},
  pages={1081-1092},
  year={2015}
}

@article{lindoetal:2010,
  title={Ability, gender, and performance standards: Evidence from academic probation},
  author={Lindo, Jason M. and Nicholas J. Sanders and Philip Oreopoulos},
  journal={American Economic Journal: Applied Economics},
  volume={2},
  number={2},
  pages={95--117},
  year={2010}
}

@article{palomba2024getting,
  title={Getting away from the cutoff in regression discontinuity designs},
  author={Palomba, Filippo},
  journal={The Stata Journal},
  volume={24},
  number={3},
  pages={371--401},
  year={2024},
  doi={10.1177/1536867X241276108}
}

@misc{Sun2023,
      title={Extrapolating Away from the Cutoff in Regression Discontinuity Designs},
      author={Yiwei Sun},
      year={2023},
      note={{arXiv}:2311.18136},
      eprint={2311.18136},
      archivePrefix={arXiv},
      primaryClass={econ.EM},
      url={https://arxiv.org/abs/2311.18136},
}

@article{Angrist/Rokkanen:2015,
author = {Joshua D. Angrist and Miikka Rokkanen},
title = {Wanna Get Away? Regression Discontinuity Estimation of Exam School Effects Away From the Cutoff},
journal = {Journal of the American Statistical Association},
volume = {110},
number = {512},
pages = {1331--1344},
year = {2015}
}

@ARTICLE{Calonico2019,
  author = {Calonico, Sebastian and Matias D. Cattaneo and Max H. Farrell and Rocio Titiunik},
  title = {Regression discontinuity designs using covariates},
  journal = {Review of Economics and Statistics},
  year = {2019},
  volume = {101},
  number = {3},
  pages = {442-451}
}

@ARTICLE{Calonico2014,
  author = {Calonico, Sebastian and Matias D. Cattaneo and Rocio Titiunik},
  title = {Robust Nonparametric Confidence Intervals for Regression Discontinuity
	Designs},
  journal = {Econometrica},
  year = {2014},
  volume = {82},
  number = {6},
  pages = {2295-2326}
}

@techreport{AAP2011,
  author      = {Abdulkadiro{\u{g}}lu, Atila and Angrist, Joshua D. and Pathak, Parag A.},
  title       = {The Elite Illusion: Achievement Effects at {Boston} and {New York} Exam Schools},
  institution = {National Bureau of Economic Research},
  type        = {Working Paper},
  number      = {17264},
  year        = {2011},
  month       = jul,
  note        = {Revised September 2011},
  doi         = {10.3386/w17264},
  url         = {https://www.nber.org/papers/w17264}
}

@incollection{DiNardoLee2011,
  author    = {DiNardo, John and Lee, David S.},
  title     = {Program Evaluation and Research Designs},
  booktitle = {Handbook of Labor Economics},
  editor    = {Ashenfelter, Orley and Card, David},
  year      = {2011},
  volume    = {4A},
  chapter   = {5},
  pages     = {463--536},
  publisher = {Elsevier},
  doi       = {10.1016/S0169-7218(11)00411-4}
}

@article{WingCook2013,
    author = {Wing, Coady and Cook, Thomas D.},
    title = {Strengthening the regression discontinuity design using additional design elements: A within-study comparison},
    journal = {Journal of Policy Analysis and Management},
    year = {2013},
    volume  = {32},
    number  = {4},
    pages   = {853-877},
}

@article{BertanhaImbens2020,
    author = {Bertanha, Marinho and Imbens, Guido W.},
    title = {External validity in fuzzy regression discontinuity designs},
    journal = {Journal of Business \& Economic Statistics},
    year = {2020},
    volume  = {38},
    number  = {3},
    pages   = {593-612},
}

@article{Hainmuelleretal2015,
    author = {Hainmueller, Jens and Hall, Andrew B. and Snyder, Jr., James M.},
    title = {Assessing the external validity of election RD estimates: An investigation of the incumbency advantage},
    journal = {The Journal of Politics},
    year = {2015},
    volume  = {77},
    number  = {3},
    pages   = {707-720},
}

@article{Imai2016,
    author = {de la Cuesta, Brandon and Imai, Kosuke},
    title = {Misunderstandings about the regression discontinuity design in the study of close elections},
    journal = {Annual Review of Political Science},
    year = {2016},
    volume  = {19},
    number  = {1},
    pages   = {375-396},
}

@article{Albaneseetal2022,
    author = {Albanese, Giuseppe and Barone, Guglielmo and de Blasio, Guido},
    title = {Populist voting and losers' discontent: Does redistribution matter?},
    journal = {European Economic Review},
    year = {2022},
    volume  = {141},
    pages   = {104000},
}

@article{Cattaneo2021,
    author = {Cattaneo, Matias D. and Keele, Luke and Titiunik, Roc{\'\i}o and Vazquez-Bare, Gonzalo},
    title = {Extrapolating treatment effects in multi-cutoff regression discontinuity designs},
    journal = {Journal of the American Statistical Association},
    volume  = {116},
    number  = {536},
    pages   = {1941-1952},
    year ={2021}
}

@article{Battistin2008,
    author = {Battistin, Erich and Rettore, Enrico},
    title = {Ineligibles and eligible non-participants as a double comparison group in regression-discontinuity designs},
    journal = {Journal of Econometrics},
    volume  = {142},
    number  = {2},
    pages   = {715-730},
    year = {2008},
}

@article{Mealli2012,
    author = {Mealli, Fabrizia and Rampichini, Carla},
    title = {Evaluating the effects of university grants by using regression discontinuity designs},
    journal = {Journal of the Royal Statistical Society Series A: Statistics in Society},
    volume  = {175},
    number  = {3},
    pages   = {775-798},
    year = {2012},
}

@ARTICLE{Hahn2001,
  author = {
Jinyong Hahn and Petra Todd and  van der Klaauw, Wilbert  },
  title = {Identification and Estimation of Treatment Effects with a Regression-Discontinuity Design},
  journal = {Econometrica},
  year = {2001},
  volume = {69},
  number = {1},
  pages = {201-209}
}

@misc{Calonico2025,
  author = {Calonico, Sebastian and Cattaneo, Matias D. and Farrell, Max H. and Palomba, Filippo and Titiunik, Roc{\'\i}o},
  title = {Treatment effect heterogeneity in regression discontinuity designs},
  note = {{arXiv}:2503.13696},
  year = {2025},
}

@ARTICLE{Imbens2008,
  author = {Guido W. Imbens and Thomas Lemieux},
  title = {Regression Discontinuity Designs: A Guide to Practice },
  journal = {Journal of Econometrics },
  year = {2008},
  volume = {142},
  pages = {615 - 635},
  number = {2},
  doi = {10.1016/j.jeconom.2007.05.001},
  issn = {0304-4076},
  url = {http://www.sciencedirect.com/science/article/pii/S0304407607001091}
}

@ARTICLE{Lee2008,
  author = {Lee, David S.},
  title = {Randomized Experiments from Non-random Selection in U.S.\ House Elections},
  journal = {Journal of Econometrics},
  year = {2008},
  volume = {142},
  number = {2},
  pages = {675-697},
}

@unpublished{Porter2003,
  author = {Jack Porter},
  title = {Estimation in the Regression Discontinuity Model},
  note = {Unpublished manuscript, Department of Economics, Harvard University},
  year = {2003}
}

@ARTICLE{Thistlethwaite1960,
  author = { Thistlethwaite, Donald L. and Campbell, Donald T. },
  title = {Regression-discontinuity analysis: An alternative to the ex post facto experiment},
  journal = {Journal of Educational Psychology},
  year = {1960},
  volume = {51},
  number = {6},
  pages = {309-317},
}

@article{HLL2022,
    author = {Hsu, Yu-Chin and Lai, Tsung-Chih and Lieli, Robert P.},
    title = {Counterfactual Treatment Effects: Estimation and Inference},
    journal = {Journal of Business and Economic Statistics},
    year = {2022},
    volume  = {40},
    pages   = {240-255},
}

\newpage
\appendix

\setcounter{table}{0}
\renewcommand{\thetable}{A.\arabic{table}}
\setcounter{figure}{0}
\renewcommand{\thefigure}{A.\arabic{figure}}
 
\clearpage
\section{Appendix: Proofs}

\begin{proof}[Proof of Theorem \ref{thm: iden1}]
By Assumption~\ref{ass: cfa},  we have 
$$
\mathbb E[Y(0)\mid R=r,X]=\gamma_0^*(r,X)=\mathbf{g}_L(r)'\delta_L(\gamma_0^*(0-,X)).
$$
By the law of iterated expectations, we have 
$$
\mathbb E[Y(0)\mid R=r]=\mathbf{g}_L(r)'\mathbb E\left[\delta_L(\gamma_0^*(0-,X))\mid R=r\right].
$$
Since $ATE(r)=\mathbb E[Y(1)\mid R=r]-\mathbb E[Y(0)\mid R=r]$, the statement of this theorem holds. 
\end{proof}

\begin{proof}[Proof of Theorem \ref{thm: robustness}]
The first part of theorem follows directly from the condition and the facts that $\mathbf{g}_L(0)'\delta_L(\gamma_0^*(0-,x))=\gamma_0^*(0-,x)$ and $Y=Y(1)$ when $R=0$. For the second part, let $r\in[0,\eta)$. Since $Y=Y(1)$ when $R\geq 0$ and $\mathbb E[Y(0)\mid R=r]=\mathbb E[\gamma_0^*(r,X)\mid R=r]$,
$$
\vartheta_L(r)-ATE(r)=\mathbb E\left[\gamma_0^*(r,X)-\mathbf{g}_L(r)'\delta_L(\gamma_0^*(0-,X))\,\middle|\,R=r\right].
$$
Then, by Taylor expansion and the regularity conditions stated for this part, $|\gamma_0^*(r,x)-\mathbf{g}_L(r)'\delta_L(\gamma_0^*(0-,x))|\leq M(x)r^{L+1}/(L+1)!$. Taking the conditional expectation given $R=r$ and using $\mathbb E[M(X)\mid R=r]\leq\bar M$ proves the bound.
\end{proof}

\begin{proof}[Proof of Theorem \ref{theorem:asym_norm}]
To simplify the expositions, we omit $r$ in the function.  
Define 
\begin{align*}
 \epsilon_1&=Y-Z_1'\beta_1,&
 \epsilon_2&=Y-h_1^{-L}(X\otimes\rho(R))'\beta_1-Z_2'\beta_2,\\
 U_1&=W_1\left[\begin{pmatrix}\epsilon_1\\Z_1\end{pmatrix}\otimes Z_1\right],&
U_2&=W_2\left[\begin{pmatrix}\epsilon_2\\X\otimes\rho(R)\\Z_2\end{pmatrix}\otimes Z_2\right],\\
 \Gamma_j&=\mathbb{E}[W_jZ_jZ_j'],&
 \widehat\Gamma_j&=\mathbb{E}_n[W_jZ_jZ_j'],\\
 \Lambda&=\mathbb{E}[W_2Z_2(X\otimes\rho(R))'],&
 \widehat\Lambda&=\mathbb{E}_n[W_2Z_2(X\otimes\rho(R))'],\\
 a_2'&=e_{p_2+1,1}'\Gamma_2^{-1},&
 \widehat a_2'&=e_{p_2+1,1}'\widehat\Gamma_2^{-1},\\
 a_1'&=h_1^{-L}e_{p_2+1,1}'\Gamma_2^{-1}\Lambda\Gamma_1^{-1},&
 \widehat a_1'&=h_1^{-L}e_{p_2+1,1}'
 \widehat\Gamma_2^{-1}\widehat\Lambda\widehat\Gamma_1^{-1},
\end{align*}
\begin{align*}
 \widehat b_1
& =
 \widehat\Gamma_1^{-1}\mathbb{E}_n[W_1Z_1\epsilon_1],
\\
\widehat b_2
& =
 \begin{pmatrix}
 h_1^{-L}\widehat\Gamma_1^{-1} & 0\\
 -h_1^{-L}\widehat\Gamma_2^{-1}\widehat\Lambda\widehat\Gamma_1^{-1}
 & \widehat\Gamma_2^{-1}
 \end{pmatrix}
 \begin{pmatrix}\mathbb{E}_n[W_1Z_1\epsilon_1]\\ \mathbb{E}_n[W_2Z_2\epsilon_2]\end{pmatrix},
\\
 m_1(t)&=\tau(t)-\sum_{j=0}^{p_1}\frac{t^j}{j!}\tau^{(j)}(0-),\mbox{ and }
 \\
 m_2(t)&=\mathbb{E}\!\left[Y-X'\sum_{j=0}^L\frac{t^j}{j!}\tau^{(j)}(0-)\,\middle|\,R=t\right]-\mathbb{E}\!\left[Y-X'\sum_{j=0}^L\frac{r^j}{j!}\tau^{(j)}(0-)\,\middle|\,R=r\right].
\end{align*}
Note that 
\begin{align*}
 \widehat\theta-ATE(r)-\mathbb{E}_n[\psi]
 &=-a_1'\mathbb{E}[W_1Z_1X'm_1(R)]
 +a_2'\mathbb{E}[W_2Z_2m_2(R)]\nonumber\\
 &\quad+(\widehat a_2-a_2)'\mathbb{E}_n[W_2Z_2\epsilon_2]
 -(\widehat a_1-a_1)'\mathbb{E}_n[W_1Z_1\epsilon_1]
\end{align*}
under Assumption~\ref{ass: cfa}, that 
\begin{align*}
 \left|\frac{\mathbb{E}_n[\widehat\psi^2]}{\mathbb{E}[\psi^2]}-1\right|
 &\leq\left|\frac{\mathbb{E}_n[\psi^2]}{\mathbb{E}[\psi^2]}-1\right|
 +\frac{\mathbb{E}_n[(\widehat\psi-\psi)^2]}{\mathbb{E}[\psi^2]}\nonumber\\
 &\quad+\frac{2\sqrt{\mathbb{E}_n[\psi^2]\mathbb{E}_n[(\widehat\psi-\psi)^2]}}
 {\mathbb{E}[\psi^2]},
\end{align*}
that 
\begin{equation*}
 \mathbb{E}[\psi^q]
 =\sum_{j=1}^2\mathbb{E}[W_j^q\epsilon_j^q(a_j'Z_j)^q],
 \qquad q\in\{2,4\},
\end{equation*}
and that 
\begin{equation*}
 \mathbb{E}_n[(\widehat\psi-\psi)^2]
 =\sum_{j=1}^2
 \begin{pmatrix}\widehat a_j-a_j\\-\widehat b_j\otimes\widehat a_j\end{pmatrix}'
 \mathbb{E}_n[U_jU_j']
 \begin{pmatrix}\widehat a_j-a_j\\-\widehat b_j\otimes\widehat a_j\end{pmatrix}.
\end{equation*}
For the rest of the proof, we are going to show 
\begin{gather}
 a_1=O(h_1^{-L}),\qquad a_2=O(1),\label{eq:proof-loadings}\\
 \widehat a_1-a_1
 =O_p\!\left[h_1^{-L}\{(nh_1)^{-1/2}+(nh_2)^{-1/2}\}\right],
 \quad \widehat a_2-a_2=O_p((nh_2)^{-1/2}),\label{eq:proof-loading-errors}\\
 \mathbb{E}_n[W_jZ_j\epsilon_j]=O_p((nh_j)^{-1/2}),\label{eq:proof-scores}\\
 \mathbb{E}[W_1^4\epsilon_1^4(a_1'Z_1)^4]=O(h_1^{-(4L+3)}),\quad
 \mathbb{E}[W_2^4\epsilon_2^4(a_2'Z_2)^4]=O(h_2^{-3}),\label{eq:proof-component-upper}\\
 \mathbb{E}_n[U_jU_j']=O_p(h_j^{-1}),\label{eq:proof-empirical-u}\\
 \mathbb{E}[W_1^2\epsilon_1^2(a_1'Z_1)^2]\geq ch_1^{-(2L+1)},\quad
 \mathbb{E}[W_2^2\epsilon_2^2(a_2'Z_2)^2]\geq ch_2^{-1},\label{eq:proof-component-lower}\\
 \mathbb{E}[W_1Z_1X'm_1(R)]=O(h_1^{p_1+1}),\qquad
 a_2'\mathbb{E}[W_2Z_2m_2(R)]=O(h_2^{p_2+1}).\label{eq:proof-bias-rates}
\end{gather}
Once we have established the above statements, we have 
$$
\sqrt{n}\mathbb{E}[\psi^2]^{-1/2}\mathbb{E}_n[\psi]\rightarrow_dN(0,1)
$$
from Lyapunov's condition $\mathbb{E}[\psi^4]/\mathbb{E}[\psi^2]^2=O(\min\{h_1,h_2\}^{-1})=o(n)$, 
$$
\widehat\theta-\operatorname{ATE}(r)-\mathbb{E}_n[\psi]
 =O_p\!\left(
 h_1^{p_1+1-L}+h_2^{p_2+1}
 +\frac{1}{nh_2}
 +\frac{h_1^{-L}}{nh_1}
 +\frac{h_1^{-L}}{n\sqrt{h_1h_2}}
 \right)=o_p(\sqrt{\mathbb{E}[\psi^2]/n})
$$
under Assumption~\ref{ass: cfa}, and 
$$
\left|\frac{\mathbb{E}_n[\widehat\psi^2]}{\mathbb{E}[\psi^2]}-1\right|
 =O_p\!\left((nh_1)^{-1/2}+(nh_2)^{-1/2}\right)
 =o_p(1).
$$
Note that $\widehat\theta=\operatorname{ATE}(r)+o_p(1)$ from the assumptions of this theorem.

\noindent\textbf{Proof of \eqref{eq:proof-loadings}.}
The change of variables yields  
\begin{equation*}
 \|\Gamma_1-f_R(0-)Q(0-)\otimes S_1\|
 +\|\Gamma_2-f_R(r)S_2\|=o(1)
\end{equation*}
and 
\begin{equation*}
 \|\Lambda\|\leq C\sup_{t}\|\mathbb{E}[X\mid R=t]\|\leq C.
\end{equation*}
By the definitions of $a_1$ and $a_2$, we have \eqref{eq:proof-loadings}.

\noindent\textbf{Proof of \eqref{eq:proof-loading-errors}.}
Since $\mathbb{E}[W_j^2\|Z_j\|^4]\leq C/h_j$ and $\mathbb{E}[W_2^2\|Z_2\|^2\|X\otimes\rho(R)\|^2]\leq C/h_2$, we have 
\begin{equation*}
 \|\widehat\Gamma_j-\Gamma_j\|=O_p((nh_j)^{-1/2}),\qquad
 \|\widehat\Lambda-\Lambda\|=O_p((nh_2)^{-1/2}).
\end{equation*}
Since the minimum eigenvalues for $\Gamma_1$ and $\Gamma_2$ are bounded away from zero,  we have \eqref{eq:proof-loading-errors}.

\noindent\textbf{Proof of \eqref{eq:proof-scores}.}
Since $\mathbb{E}[W_j^2\|Z_j\|^2\epsilon_j^2]
 \leq \frac{C}{h_j}$, we have \eqref{eq:proof-scores}. 

\noindent\textbf{Proof of \eqref{eq:proof-component-upper}.}
Since $\mathbb{E}[W_j^4\|Z_j\|^4\epsilon_j^4]\leq Ch_j^{-3}$,
By \eqref{eq:proof-loadings}, we have \eqref{eq:proof-component-upper}.

\noindent\textbf{Proof of \eqref{eq:proof-empirical-u}.}
They follow from 
\begin{align*}
 \mathbb{E}\|U_1\|^2
 &=\mathbb{E}[W_1^2\|Z_1\|^2(\epsilon_1^2+\|Z_1\|^2)]\leq C/h_1,\\
 \mathbb{E}\|U_2\|^2
 &=\mathbb{E}[W_2^2\|Z_2\|^2(\epsilon_2^2+\|X\otimes\rho(R)\|^2+\|Z_2\|^2)]\leq C/h_2.
\end{align*}

\noindent\textbf{Proof of \eqref{eq:proof-component-lower}.} We are going to show that 
\begin{align*}
 &(h_1^L a_1)'\Bigl(h_1\mathbb{E}\!\left[
 W_1^2\left(\mathbb{E}[XX'\epsilon_1^2\mid R]
 \otimes\mathbf g_{p_1}(R/h_1)\mathbf g_{p_1}(R/h_1)'\right)
 \right]\Bigr)(h_1^L a_1)\mbox{ and }\\
 &a_2'\Bigl(h_2\mathbb{E}\!\left[
 W_2^2\mathbb{E}[\epsilon_2^2\mid R]\,
 \mathbf g_{p_2}\!\left(\frac{R-r}{h_2}\right)
 \mathbf g_{p_2}\!\left(\frac{R-r}{h_2}\right)'
 \right]\Bigr)a_2
\end{align*}
are bounded away from zero. 
The minimum eigenvalues for the matrices in the above quadratic forms are bounded away from zero for sufficiently large $n$, because 
\begin{align*}
 &h_1\mathbb{E}\!\left[
 W_1^2\left(\mathbb{E}[XX'\epsilon_1^2\mid R]
 \otimes\mathbf g_{p_1}(R/h_1)\mathbf g_{p_1}(R/h_1)'\right)
 \right]\\&\quad=\Sigma(0-)f_R(0-)
 \otimes 
 \int_{u<0}{K_1}(u)^2\mathbf{g}_{p_1}(u)\mathbf{g}_{p_1}(u)'du
 +o(1)
 \mbox{ and }\\
 &h_2\mathbb{E}\!\left[
 W_2^2\mathbb{E}[\epsilon_2^2\mid R]\,
 \mathbf g_{p_2}\!\left(\frac{R-r}{h_2}\right)
 \mathbf g_{p_2}\!\left(\frac{R-r}{h_2}\right)'
 \right]
 \\&\quad= \mathbb{E}[\epsilon_2^2\mid R=r]f_R(r)\int{K_2}(u)^2\mathbf{g}_{p_2}(u)\mathbf{g}_{p_2}(u)'du+o(1).
\end{align*}
The norms for $\|h_1^La_1\|$ and $\|a_2\|$ are bounded away from zero, because  
$$ 
\|h_1^La_1\|\|\Gamma_1\|
\geq
 \|h_1^La_1'\Gamma_1\|
 =
 \|\mathbb{E}[X\mid R=r]\otimes\rho(r)\|+o(1)
 =
 \|\mathbb{E}[X\mid R=r]\|\|\rho(r)\|+o(1)
$$
and 
$$
\|\Gamma_2\|\|a_2\|\geq\|\Gamma_2a_2\|= \|e_{p_2+1,1}\|=1.
$$

\noindent\textbf{Proof of \eqref{eq:proof-bias-rates}.}
By the Taylor expansion and the bounded $(p_1+1)$-th derivative of $m_1$, we have 
\begin{equation*}
 \|\mathbb{E}[W_1Z_1X'm_1(R)]\|
 \leq \mathbb{E}[W_1\|Z_1\|\|X\|]\sup_{-Ch_1\leq t<0}\|m_1(t)\|
 \leq Ch_1^{p_1+1}.
\end{equation*}
Moreover, we have the Taylor expansion 
$$
m_2(R)
=\sum_{\ell=1}^{p_2}
  \frac{m_2^{(\ell)}(r)}{\ell!}(R-r)^\ell+
\frac{(R-r)^{p_2+1}}{p_2!}
\int_0^1(1-u)^{p_2}
m_2^{(p_2+1)}\!\bigl(r+u(R-r)\bigr)\,du,
$$
and 
\begin{align*}
a_2'\mathbb{E}[W_2Z_2m_2(R)]
&=
e_{p_2+1,1}'\Gamma_2^{-1}\mathbb{E}\!\left[W_2Z_2m_2(R)\right]\nonumber\\
&=
e_{p_2+1,1}'\Gamma_2^{-1}\mathbb{E}\!\left[W_2Z_2\sum_{\ell=1}^{p_2}
  \frac{m_2^{(\ell)}(r)}{\ell!}(R-r)^\ell\right]\nonumber\\&
\quad+e_{p_2+1,1}'\Gamma_2^{-1}\mathbb{E}\!\left[W_2Z_2\frac{(R-r)^{p_2+1}}{p_2!}
\int_0^1(1-u)^{p_2}
m_2^{(p_2+1)}\!\bigl(r+u(R-r)\bigr)\,du\right]\nonumber\\ 
&=
e_{p_2+1,1}'\Gamma_2^{-1}\mathbb{E}\!\left[W_2Z_2\frac{(R-r)^{p_2+1}}{p_2!}
\int_0^1(1-u)^{p_2}
m_2^{(p_2+1)}\!\bigl(r+u(R-r)\bigr)\,du\right]\nonumber\\ 
&=O(h_2^{p_2+1}).
\end{align*}
\end{proof}

\end{document}